\documentclass[10pt]{article}

\usepackage[preprint]{tmlr}

\usepackage{hyperref}
\usepackage{url}
\usepackage{booktabs}
\usepackage{amsmath,amssymb,amsfonts,amsthm}
\usepackage{nicefrac}
\usepackage{microtype}
\usepackage{xcolor}
\usepackage{graphicx}
\usepackage{algorithm}
\usepackage{algorithmic}
\usepackage{tikz}
\usepackage{placeins}
\usepackage{listings}
\usepackage{xspace}
\usetikzlibrary{arrows.meta}

\newcommand{\Stan}{\textsf{Stan}\xspace}
\usetikzlibrary{arrows.meta,patterns}

\theoremstyle{definition}
\newtheorem{definition}{Definition}

\theoremstyle{remark}
\newtheorem{remark}{Remark}[section]

\title{Hamiltonian Monte Carlo \\ for Bayesian Inference on Privatized Data}

\author{
  \name Arin Chang \email chan1074@purdue.edu \\
  \addr Department of Statistics\\
  Purdue University\\
  West Lafayette, IN 47906
  \AND
  \name Jordan Awan\thanks{Jordan Awan was supported by the National
Science Foundation under Grant No.~SES-2610910.} \email jaa557@pitt.edu \\
  \addr Department of Statistics\\
  University of Pittsburgh\\
  Pittsburgh, PA 15260
  \AND
  \name Vinayak Rao \email varao@purdue.edu \\
  \addr Department of Statistics\\
  Purdue University\\
  West Lafayette, IN 47906
}

\def\month{09}
\def\year{2026}
\def\openreview{\url{https://openreview.net/forum?id=XXXX}}

\begin{document}

\maketitle

\begin{abstract}
Bayesian inference from privatized data is commonly carried out by data-augmentation Markov chain Monte Carlo (MCMC), which imputes the confidential data and alternates conditional Gibbs updates of the latent data and model parameters. We show that the difficulty of this target depends on how privacy noise interacts with the parameterization. As the noise grows, the release constrains the latent data less, and the augmented posterior inherits the strong parameter–data dependence of the underlying hierarchical model, causing alternating updates to mix poorly. We propose sampling the augmented posterior jointly with Hamiltonian Monte Carlo (HMC), implemented directly in Stan with the privacy mechanism entering as a likelihood term. In centered coordinates, this can result in a posterior funnel geometry that constrains the HMC step size. We show that non-centered parameterizations, which Gibbs samplers cannot exploit without losing conjugacy, remove much of this geometry. We compare HMC and Gibbs samplers in three simulation studies in a Gaussian location-scale model, hierarchical linear regression, and logistic regression via objective perturbation.
\end{abstract}

\section{Introduction}
Differential privacy (DP) has emerged as the gold standard for privacy-preserving data analysis, providing rigorous mathematical guarantees that limit information leakage about individuals in a dataset \citep{dwork2006calibrating, dwork2014algorithmic}. At its core, DP ensures that the presence or absence of any single individual's data has minimal impact on the analysis output, typically achieved by adding carefully calibrated noise to query responses or summary statistics. This framework has been widely adopted in practice, from the U.S. Census Bureau's disclosure avoidance system \citep{abowd2023confidentiality} to privacy-preserving data collection practices at technology companies such as Google and Apple \citep{erlingsson2014rappor,tang2017privacy}. However, DP constrains how confidential data can be accessed and analyzed. 

We study Bayesian inference when the analyst observes only a noise-infused statistic or parameter estimate and must infer the underlying model parameters without access to the raw data. Although DP allows for all of the details of the noise-infusing privacy mechanism to be publicly known, it is still computationally difficult to perform Bayesian inference by incorporating the distribution of the privacy mechanism into the posterior distribution.

\citet{ju2022data} offer a general-purpose framework as a solution to this problem via data augmentation Markov chain Monte Carlo (MCMC), by imputing the unobserved confidential data and combining its statistical model with the known distribution of the privacy mechanism \citep{williams2010probabilistic,ju2022data}. This converts inference from a privatized release into sampling from an expanded posterior over the model parameters and latent data, converting a previously intractable posterior into a tractable though high-dimensional one. They then sample from this augmented posterior with a Metropolis-within-Gibbs sampler with conditional updates. Although data augmentation avoids direct evaluation of the marginal
likelihood, it is known that the augmented posterior is often characterized by strong posterior dependence between the parameters and latent confidential data which can be challenging for the Metropolis-within-Gibbs sampler \citep{eng2024dapper}. 

To address the challenge of a sampler navigating this strong posterior dependence, we propose applying Hamiltonian Monte Carlo (HMC) \citep{neal2011mcmc, betancourt2017conceptual} to perform gradient-based joint updates of the parameters and data to more effectively explore the joint posterior with better mixing. These joint gradient-based updates allow the sampler to move coherently
along strongly correlated posterior directions that are difficult for
conditional Gibbs updates to explore.

We further investigate how privacy noise shapes the geometry of the
augmented posterior and the efficiency of HMC. Under strong privacy protection,
the release provides limited information about the latent data, so
the posterior distribution is largely governed by the underlying hierarchical model. Under the parameterization of the original hierarchical model, this dependence can
produce directions with geometry that exhibit dramatic variations in curvature that restricts HMC step sizes and affects MCMC mixing. This motivates exploring the impact of different parameterizations for inference on privatized data based on prior literature on HMC for hierarchical models. 

\subsection{Our contributions}
More specifically, our contributions are as
follows:
\begin{enumerate}
    \item We propose using HMC for Bayesian inference from privatized data, demonstrating that implementations in \Stan perform well.
    \item We find that with the properly chosen parameterization, HMC drastically outperforms prior methods. For the simulation studies we considered, we identified effective parameterizations.
    \item We compare Metropolis-within-Gibbs and HMC in simulation studies of a Gaussian location-scale model, hierarchical linear regression, and logistic regression via objective perturbation. To the best of our knowledge, our paper is the first to do a Bayesian analysis of logistic regression using objective perturbation, which may be of independent interest. 

\end{enumerate}
An implication of our work is that when applicable, we recommend HMC as a default algorithm for Bayesian inference from privatized data, because of both its performance as well as the ease of implementation in \Stan, a popular framework for Bayesian modeling. We believe that our findings will boost the utility of analyzing privatized data and increase the adoption of Bayesian inference from privatized data. 

\subsection{Related work}
Performing valid statistical inference from privatized data is a challenging problem that has received increased attention recently. Bayesian approaches such as \citet{williams2010probabilistic} formulate this problem by combining
a generative data model with the known privacy mechanism to infer
latent data and model parameters. Subsequent work develops variational
approximations \citep{karwa2015private} and noise-aware Bayesian
methods for exponential families, linear regression, and generalized
linear models
\citep{bernstein2018differentially,bernstein2019differentially,
kulkarni2021differentially}. These methods demonstrate the importance
of incorporating privacy noise into posterior inference, often using
sufficient statistics or approximate summary distributions to reduce
computational complexity. \citet{xiong2025simulation} further develop simulation-based Bayesian
inference methods that use neural conditional density estimators
to approximate the posterior given privatized query results, and \citet{awan2026large} develop asymptotically valid imputation-based
Bayesian approximations. Frequentist approaches for statistical inference from privatized data include parametric bootstrap, simulation-based confidence
sets, and indirect estimation
\citep{ferrando2022parametric,awan2025simulation,wang2025optimal}. 

Our closest methodological predecessor is
\citet{ju2022data}, who introduce a general data-augmentation MCMC
framework that alternates between parameter updates and
latent-data updates. The accompanying \texttt{dapper}
framework \citep{eng2024dapper} discusses slow mixing when the
complete-data conditional posterior is narrow relative to the
marginal private posterior. Alternative approaches include a rejection sampler
\citep{gong2022exact}, noise-aware variational inference
\citep{alrawajfeh2025noise}, and particle filtering
\citep{chen2026particle}.
HMC has also been used for summary-based private-posterior
approximations \citep{kulkarni2021differentially}. We investigate
joint HMC updates of the parameters and augmented data, emphasizing
its performance relative to alternating updates and their
sensitivity to privacy-dependent posterior geometry.

Data augmentation MCMC is a classical tool for posterior computation
\citep{tanner1987calculation}, and its efficiency depends on the
dependence revealed by the augmentation and parameterization, motivating non-centered parameterizations \citep{papaspiliopoulos2003noncentered, papaspiliopoulos2007general}.
Although HMC permits coordinated movement
through dependent distributions \citep{neal2011mcmc}, hierarchical
geometry can still impair its efficiency
\citep{betancourt2015hamiltonian}. 

An alternative line of work combining Bayesian methods and DP uses posterior sampling itself as a privacy mechanism
\citep{wang2015privacy,foulds2016theory}; we emphasize that in this paper, we instead condition on an existing
privatized release and incorporate its mechanism into the statistical inference.

\section{Bayesian analysis of privatized data}
In this section, we introduce background on DP and MCMC, as well as the Bayesian model that we are studying. 

\subsection{Differential privacy}
\label{sec:background_dp}
DP provides a rigorous mathematical framework for quantifying and bounding the privacy risk associated with data analysis \citep{dwork2006calibrating}. Instead of releasing exact quantities based on a confidential dataset $x$ to the public, a privatized quantity $s_{\mathrm{dp}}$ is released according to a privacy mechanism following density $p(s_{\mathrm{dp}}\mid x)$ with probability measure $P$. A privacy mechanism is a function that takes as input a dataset $x \in \mathcal{X}^n$ and outputs a randomized output $s_{\mathrm{dp}}\in\mathcal{Y}$. We assume in this work that the size of the dataset $n$ is fixed and known. 

\begin{definition}[$(\epsilon, \delta)$-DP]
A privacy mechanism with released output $s_{\mathrm{dp}} \sim p(\cdot\mid x)$ satisfies $(\epsilon, \delta)$-DP if for all neighboring datasets $x, x'$ differing in one record (Hamming distance of 1) and for all measurable sets $O\in\mathcal{Y}$,
\begin{equation}
    P(s_{\mathrm{dp}}\in O\mid x) \leq e^{\epsilon} P(s_{\mathrm{dp}}\in O\mid x') + \delta.
\end{equation}
\end{definition}

The parameter $\epsilon$ controls the multiplicative change in the output
distribution between neighboring datasets, while $\delta$ permits a small
additive relaxation of the privacy guarantee. In order to choose the appropriate noise scale for the density $p(s_{\mathrm{dp}}\mid x)$, one must bound the \textit{sensitivity} of the computed quantity, defined as $\Delta_2(f)=\sup_{x\sim x'}\left\|f(x)-f(x')\right\|_2$. This is the largest possible change in the computed quantity caused by changing one record in the dataset. A common approach to bound the sensitivity of such a computed quantity is by clamping the confidential data $x$ to be within a prespecified range $[-C,C]$. The clamped value of a scalar observation $x$ would then be $[x]_C=\max\{-C,\min\{x,C\}\}$. 

DP also satisfies basic properties such as security without obscurity, post-processing, and composition: 
\begin{itemize}
    \item \textbf{Security without obscurity:} All details of the privacy mechanism can be made public by the trusted data curator without compromising the privacy guarantee, making it so that inference from privatized data easily fits within the Bayesian framework. This includes the density $p(s_{\mathrm{dp}}\mid x)$, clamping threshold $C$ to which each data point is clamped to the range $[-C,C]$, and any other privacy-specific hyperparameters. Here the density $p(s_{\mathrm{dp}}\mid x)$ refers to a conditional density on a generic $x$, while the true data $x$ remains confidential.
    \item \textbf{Post-processing:} Suppose the release $s_{\mathrm{dp}}\sim p(\cdot\mid x)$
satisfies $(\epsilon,\delta)$-DP. Any measurable, possibly
randomized transformation of $s_{\mathrm{dp}}$ whose
conditional distribution given $s_{\mathrm{dp}}$ does not
depend on $x$ also satisfies $(\epsilon,\delta)$-DP
\citep{dwork2014algorithmic}.
Consequently, posterior inference based solely on
$s_{\mathrm{dp}}$ and public information incurs no
additional privacy cost.
\item \textbf{Composition:} Suppose two releases
$s_{\mathrm{dp},1}\sim p_1(\cdot\mid x)$ and
$s_{\mathrm{dp},2}\sim p_2(\cdot\mid x)$ satisfy
$(\epsilon_1,\delta_1)$-DP and $(\epsilon_2,\delta_2)$-DP,
respectively, under the same adjacency relation.
If the releases are conditionally independent given $x$,
their joint release $(s_{\mathrm{dp},1},s_{\mathrm{dp},2})$
satisfies $(\epsilon_1+\epsilon_2,\delta_1+\delta_2)$-DP
\citep{dwork2014algorithmic}.

\end{itemize}

\paragraph{Proposition 1: Gaussian mechanism.}
Let $t(x)\in\mathbb{R}^k$ have sensitivity
$\Delta_2(t)>0$.
The Gaussian mechanism releases
\[
s_{\mathrm{dp}} = t(x) + Z,
\qquad
Z\sim\mathcal{N}_k(0,\sigma_{\mathrm{dp}}^2 I_k).
\]
For $\epsilon>0$ and $\delta\in(0,1)$, this mechanism satisfies
$(\epsilon,\delta)$-DP if and only if
\[
\Phi\!\left(
\frac{\Delta_2(t)}{2\sigma_{\mathrm{dp}}}
-\frac{\epsilon\sigma_{\mathrm{dp}}}{\Delta_2(t)}
\right)
-
e^\epsilon
\Phi\!\left(
-\frac{\Delta_2(t)}{2\sigma_{\mathrm{dp}}}
-\frac{\epsilon\sigma_{\mathrm{dp}}}{\Delta_2(t)}
\right)
\leq \delta,
\]
where $\Phi$ is the standard normal cumulative distribution
function \citep{balle2018improving}.
We use analytic Gaussian calibration, selecting the smallest
$\sigma_{\mathrm{dp}}>0$ satisfying this condition through
numerical root-finding.

\paragraph{Proposition 2: objective perturbation.} 
Objective perturbation is a mechanism for privately releasing the solution
to an empirical risk minimization problem \citep{chaudhuri2011differentially,kifer2012private}. Let $Q_x(\beta)= \frac{1}{n}\sum_{i=1}^{n}\ell(\beta;x_i)+\frac{\gamma}{2n}R(\beta)$
denote a regularized empirical objective with regularization function $R$. Objective perturbation draws a
random vector $V\sim N(0, \sigma_{\mathrm{dp}}^2)$ and releases $\widetilde{\beta}
    =
    \arg\min_{\beta}
    \left\{
        Q_x(\beta)+\frac{1}{n}V^\top\beta
    \right\}.$
    
Unlike output perturbation, which adds noise to a previously computed
estimator, objective perturbation adds noise to the objective function before minimizing. Under appropriate assumptions on the loss, regularization parameter $\gamma$, and
$\sigma_{\mathrm{dp}}^2$, $\tilde{\beta}$ satisfies $(\epsilon,\delta)$-DP \citep{kifer2012private}.

For Bayesian inference, we require the conditional density of the
released optimizer, $p(\widetilde{\beta}\mid x)$. Suppose that
$\beta\in\mathbb{R}^d$ and that, for each fixed dataset $x$,
$Q_x$ is twice continuously differentiable and strongly convex. These conditions hold for the logistic regression model considered
in our experiments with quadratic regularization
$R(\beta)=\|\beta\|_2^2$ and $\gamma>0$. The perturbed objective then has a unique minimizer so that $\tilde{\beta}$ must satisfy $\sum_{i=1}^{n}\nabla\ell(\tilde{\beta};x_i)
+\frac{\gamma}{2}\nabla R(\tilde{\beta})+V=0$. By solving the above equation for $V$ in terms of $\tilde{\beta}, x$, which we call $V(\tilde{\beta};x)$, we can obtain the pdf of the output of the objective perturbation mechanism via change of variables:

\begin{equation}
    p(\tilde{\beta}\mid x)=f_V\!\left(V(\tilde{\beta};x)\right)\left|\det\left(\nabla V(\tilde{\beta};x)\right)\right|.
\end{equation}

\subsection{Bayesian model}
\label{sec:problem_setup}
Let $x=(x_1,\ldots,x_n)$ denote the confidential dataset, where $x_i\in\mathcal{X}$ is the record
associated with individual $i$. Depending on the application, $x_i$ may
contain a single value or both covariates and a response. Let
$\theta\in\Theta\subset \mathbb{R}^p$ denote the unknown parameters of the data-generating
model. We require that both $\mathcal{X}$ and $\Theta$ are subsets of a Euclidean space, and model the process as follows:
\[
    \theta\sim p(\theta),
    \qquad
    x\mid\theta\sim p(x\mid\theta), 
    \qquad 
    s_{\mathrm{dp}}\mid x\sim p(s_{\mathrm{dp}}\mid x),
\]
where the prior $p(\theta)$ and likelihood $p(x\mid\theta)$ are part of the Bayesian model, and $p(s_{\mathrm{dp}}\mid x)$ is the privacy mechanism. We assume all three distributions are known, and that $x_1,\ldots,x_n$ are independent and identically distributed (i.i.d.) draws from $p(x_i\mid\theta)$. As the analyst, we do not observe the data $x$, but only observe $s_{\mathrm{dp}}$ which was released according to a privacy mechanism with density $p(s_{\mathrm{dp}}\mid x)$. Our inferential target is the following posterior:

\begin{equation}
    p(\theta, x\mid s_{\mathrm{dp}})
    \propto
    p(s_{\mathrm{dp}}\mid x)\,
    p(x\mid\theta)\,p(\theta).
\label{eq:augmented}
\end{equation}

This target comes from data augmentation: in many cases, practitioners are solely interested in $\theta$ but its posterior distribution is intractable, requiring the integration over $x_1,\dots,x_n$; however, the latent $x$ can be imputed, making the joint posterior now tractable for MCMC algorithms which correctly target $p(\theta, x\mid s_{\mathrm{dp}})$. Discarding the samples of $x$ then leaves samples from the marginal posterior of $\theta\mid s_{\mathrm{dp}} $. As a result of data augmentation, inference from the posterior is a high-dimensional problem with $n+p$ dimensions, where $n$ is typically large.

\subsection{Markov chain Monte Carlo (MCMC)}
\label{sec:background_mcmc}
MCMC is a class of  algorithms used to sample from a target distribution by constructing a Markov chain which has as its stationary distribution the target distribution of interest. They are the workhorse of Bayesian inference, making it important to optimize MCMC methods for inference from privatized data

One such MCMC method is Gibbs sampling, which samples from a joint distribution by iteratively drawing each component from its full conditional distribution
\citep{gelfand1990sampling}. In the case of our target distribution
$p(\theta, x\mid s_{\mathrm{dp}})$, the Metropolis-within-Gibbs sampler of \citet{ju2022data} alternates between updating $\theta^{(t)}$ given $x^{(t)}$, and $x^{(t)}$ one component at a time conditional on all the other components and $\theta^{(t)}$. 
Under standard regularity conditions, this chain has \eqref{eq:augmented} as its stationary distribution. Although \citet{ju2022data} show that their method leverages properties of the  privacy mechanism to ensure minimal dependence between latent records, strong dependence between $\theta$
and $x$ still poses a bottleneck in mixing performance. This limitation is illustrated
by a toy example in \citet{eng2024dapper}, where mixing
deteriorates under strong privacy protection.

We propose using HMC \citep{duane1987hybrid,neal2011mcmc}, an alternative MCMC method, to target \eqref{eq:augmented}. To combat the challenge of alternating update samplers when there is strong dependence between $\theta$ and $x$, we would like to update $\theta$ and $x$ jointly. HMC makes this possible by using gradient information to
efficiently explore high-dimensional directions. Specifically, HMC works by taking steps of a given step size $\tau$ for a given number of steps $L$ per iteration along the target posterior using the gradient of an augmented posterior. Smaller values of $\tau$ 
improve the accuracy of the numerical integration, while $L$, also known as the number of leapfrog steps, controls the
trajectory length and hence the tradeoff between exploration and
computational cost. HMC also uses a mass matrix $M$, which accounts for
differences in scale and dependence across directions of the posterior.
An appropriately chosen mass matrix can therefore substantially improve
sampling efficiency; one approach is to construct it using local curvature
information from the negative Hessian of the log-posterior. Further
details of HMC are provided in section~\ref{app:hmc} of the appendix.

Extensions of HMC automate the selection of its tuning parameters.
In particular, the No-U-Turn Sampler (NUTS) adaptively selects the
trajectory length by stopping its expansion when the trajectory begins
to double back on itself, reducing the need for manual tuning
\citep{hoffman2014no}. In \Stan, NUTS is combined with step-size and
mass-matrix adaptation during warmup to accommodate the scale and
geometry of the target distribution \citep{carpenter2017stan}.

Because each HMC update
requires multiple gradient evaluations, its improved exploration comes at
a higher cost per iteration than Gibbs sampling. We therefore evaluate
whether this additional computational cost is offset by sufficient improvements in mixing efficiency. 

\begin{figure}[htbp]
\centering
\makebox[\textwidth][c]{%
\begin{minipage}[c]{0.42\textwidth}
  \centering
  \resizebox{\linewidth}{!}{%
    \begin{tikzpicture}[scale=0.5, >=Latex]
\definecolor{PriorBlue}{RGB}{70,120,180}
\definecolor{LikelihoodGreen}{RGB}{60,160,100}
\definecolor{PostPurple}{RGB}{135,65,170}

\tikzset{
  priorfill/.style={
    fill=PriorBlue!40,
    draw=none
  },
  likelihoodfill/.style={
    fill=LikelihoodGreen!35,
    draw=none
  },
  posteriorfill/.style={
    fill=PostPurple!65,
    draw=none
  },
  ellipseoutline/.style={
    draw=PriorBlue!80!black,
    very thick
  },
  stripoutline/.style={
    draw=LikelihoodGreen!70!black,
    dashed,
    thick
  },
  axisstyle/.style={->, thick},
  paneltitle/.style={font=\bfseries\small, align=center},
  panellabel/.style={font=\footnotesize, align=center},
  legendlabel/.style={font=\small, anchor=west}
}

%

\newcommand{\postpanel}[9]{%
\begin{scope}[xshift=#1cm, yshift=#2cm]

    \pgfmathsetmacro{\stripcenter}{#8}
    \pgfmathsetmacro{\striplower}{\stripcenter-#7}
    \pgfmathsetmacro{\stripupper}{\stripcenter+#7}

    \node[paneltitle] at (0,3.35) {#3\\#4};

    \fill[
        priorfill,
        rotate around={45:(0,0)}
    ]
        (0,0) ellipse (#5cm and #6cm);

    \begin{scope}
        \clip (-2.8,-2.5) rectangle (2.8,2.5);

        \fill[likelihoodfill]
            (-2.8,\striplower)
            rectangle
            (2.8,\stripupper);

        \begin{scope}
            \clip[
                rotate around={45:(0,0)}
            ]
                (0,0) ellipse (#5cm and #6cm);

            \fill[posteriorfill]
                (-2.8,\striplower)
                rectangle
                (2.8,\stripupper);
        \end{scope}

        \draw[stripoutline]
            (-2.8,\striplower)
            --
            (2.8,\striplower);

        \draw[stripoutline]
            (-2.8,\stripupper)
            --
            (2.8,\stripupper);
    \end{scope}

    \draw[
        ellipseoutline,
        rotate around={45:(0,0)}
    ]
        (0,0) ellipse (#5cm and #6cm);

    \draw[axisstyle]
        (-2.8,0) -- (2.8,0)
        node[right] {$\theta$};

    \draw[axisstyle]
        (0,-2.5) -- (0,2.5)
        node[above] {$x$};

    \node[panellabel] at (0,-2.95) {#9};

\end{scope}
}


\postpanel{0}{0}
  {}
  {}
  {2.35}{0.28}{0.32}{0.75}
  {}


\postpanel{6.5}{0}
  {}
  {}
  {1.65}{1.05}{0.32}{0.75}
  {}


\postpanel{0}{-7.1}
  {}
  {}
  {2.35}{0.28}{0.85}{0.25}
  {}


\postpanel{6.5}{-7.1}
  {}
  {}
  {1.65}{1.05}{0.85}{0.25}
  {}


\node[font=\bfseries\small, rotate=90]
    at (-3.9,0)
    {small privacy noise};

\node[font=\bfseries\small, rotate=90]
    at (-3.9,-7.1)
    {large privacy noise};

\node[font=\bfseries\small]
    at (0,4.15)
    {strong $\theta$--$X$ coupling};

\node[font=\bfseries\small]
    at (6.5,4.15)
    {weak $\theta$--$X$ coupling};


\begin{scope}[yshift=-10.9cm]

    \fill[priorfill, draw=PriorBlue!80!black]
        (-2.6,-0.18) rectangle (-2.05,0.18);
    \node[legendlabel] at (-1.85,0)
        {prior $p(\theta,x)$};

    \fill[likelihoodfill, draw=LikelihoodGreen!70!black]
        (2.2,-0.18) rectangle (2.75,0.18);
    \node[legendlabel] at (2.95,0)
        {likelihood $p(s_{\mathrm{dp}}\mid x)$};

    \fill[posteriorfill, draw=PostPurple!80!black]
        (9.2,-0.18) rectangle (9.75,0.18);
    \node[legendlabel] at (9.95,0)
        {joint posterior};

\end{scope}
    \end{tikzpicture}%
  }
\end{minipage}%
\hspace{0.02\textwidth}%
\begin{minipage}[c]{0.56\textwidth}
  \centering
  \resizebox{\linewidth}{!}{%
    \begin{tikzpicture}[>=Latex]
    \definecolor{GibbsPurple}{RGB}{120,20,160}
\definecolor{HMCBlue}{RGB}{0,65,150}

\tikzset{
  contour/.style={
    fill=purple!18,
    draw=none,
    rotate around={35:(0,0)}
  },
  outercontour/.style={
    draw=black!50,
    dashed,
    thick,
    rotate around={35:(0,0)}
  },
  gibbsstep/.style={GibbsPurple, very thick, -Latex},
  hmcstep/.style={HMCBlue, very thick, -Latex},
  axisstyle/.style={->, thick},
  title/.style={font=\bfseries\Large}
}

\newcommand{\drawposterior}{%
  \draw[contour, fill opacity=0.25]
    (0,0) ellipse (3.0cm and 0.75cm);
  \draw[contour, fill opacity=0.35]
    (0,0) ellipse (2.35cm and 0.55cm);
  \draw[contour, fill opacity=0.45]
    (0,0) ellipse (1.65cm and 0.38cm);
  \draw[contour, fill opacity=0.55]
    (0,0) ellipse (0.95cm and 0.22cm);
  \draw[outercontour]
    (0,0) ellipse (3.25cm and 0.85cm);

  \draw[axisstyle]
    (-3.1,0) -- (3.1,0)
    node[right, font=\large] {$\theta$};
  \draw[axisstyle]
    (0,-2.35) -- (0,2.35)
    node[above, font=\large] {$x$};
}

\begin{scope}
  \node[title, GibbsPurple] at (0,3.05) {Gibbs};
  \drawposterior
\draw[gibbsstep] (-2.35,-1.55) -- (-1.75,-1.55);
\draw[gibbsstep] (-1.75,-1.55) -- (-1.75,-1.05);
\draw[gibbsstep] (-1.75,-1.05) -- (-0.95,-1.05);
\draw[gibbsstep] (-0.95,-1.05) -- (-0.95,-0.35);
\draw[gibbsstep] (-0.95,-0.35) -- (-0.15,-0.35);
\draw[gibbsstep] (-0.15,-0.35) -- (-0.15, 0.45);
\draw[gibbsstep] (-0.15, 0.45) -- ( 0.75, 0.45);
\draw[gibbsstep] ( 0.75, 0.45) -- ( 0.75, 1.10);
\draw[gibbsstep] ( 0.75, 1.10) -- ( 1.55, 1.10);
\draw[gibbsstep] ( 1.55, 1.10) -- ( 1.55, 1.65);

\fill[GibbsPurple] (-2.35,-1.55) circle (3pt);
\fill[GibbsPurple] ( 1.55, 1.65) circle (3pt);
\end{scope}

\begin{scope}[xshift=7.2cm]
  \node[title, HMCBlue] at (0,3.05) {HMC};
  \drawposterior

  \draw[hmcstep]
    (-2.45,-1.55)
    .. controls (-1.65,-0.95) and (-0.95,-0.40)
    .. (-0.25,0.10)
    .. controls (0.55,0.70) and (1.25,1.20)
    .. (2.25,1.55);

  \draw[hmcstep]
    (-2.05,-1.25)
    .. controls (-1.05,-0.85) and (-0.10,-0.25)
    .. (0.85,0.45)
    .. controls (1.55,0.95) and (2.10,1.25)
    .. (2.45,1.70);

  \foreach \p in {
    (-2.45,-1.55),(-1.55,-0.85),(-0.65,-0.20),
    (0.25,0.35),(1.15,0.95),(2.25,1.55)
  } {
    \fill[HMCBlue] \p circle (3pt);
  }
\end{scope}
    \end{tikzpicture}%
  }
\end{minipage}%
}
\caption{Schematic illustration of posterior geometry under
different privacy noise levels and parameter--data coupling
(left), and Gibbs and HMC updates in a correlated posterior
(right). The blue ellipses in the left plot represent high-density
regions of the joint prior $p(\theta,x)$, the green horizontal strips
represent high-likelihood regions of $p(s_{\mathrm{dp}}\mid x)$, and the purple intersections
depict the corresponding high-density regions of the augmented
posterior
$p(\theta,x\mid s_{\mathrm{dp}})
\propto p(\theta,x)p(s_{\mathrm{dp}}\mid x)$. 
}
\label{fig:posterior_concentration}
\end{figure}
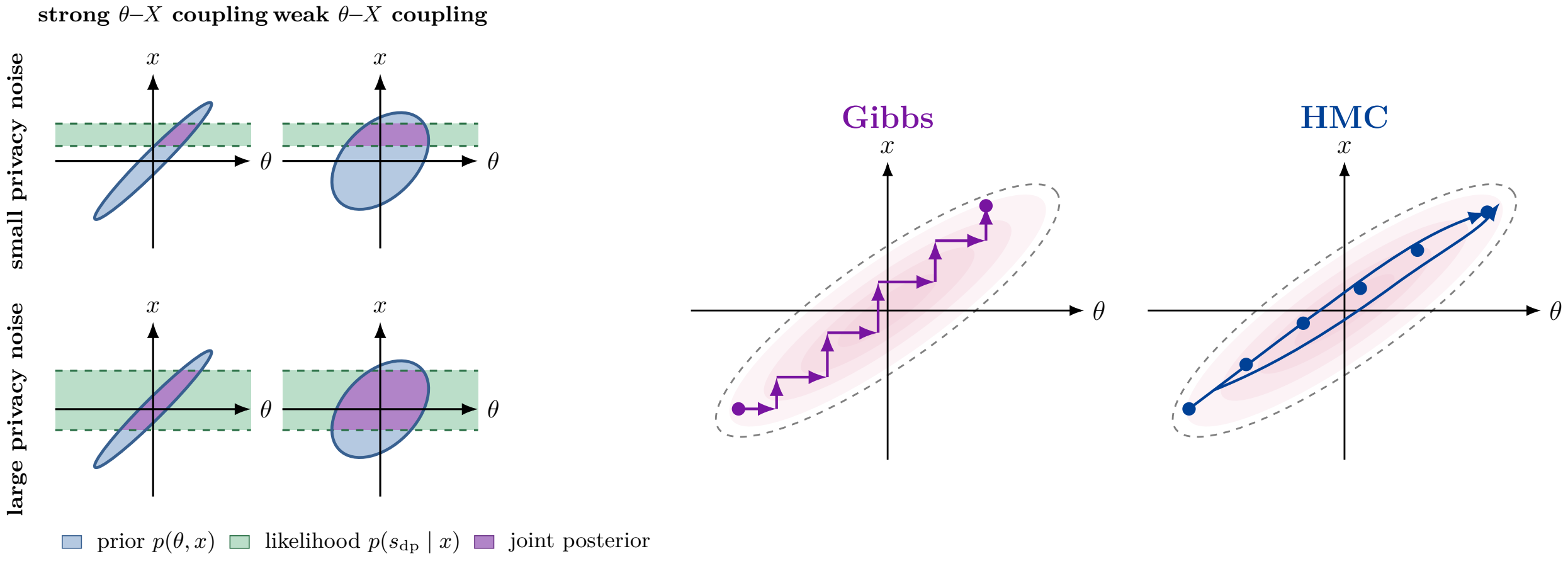

\section{HMC for Bayesian inference from privatized data}
\label{sec:private_hmc}

To address the parameter--latent data coupling that limits Gibbs sampling,
we apply HMC to update $(\theta,x)$ jointly under the augmented posterior
\[
p(\theta,x\mid s_{\mathrm{dp}})
\propto
p(s_{\mathrm{dp}}\mid x)\,p(x\mid\theta)\,p(\theta).
\]
Implementation requires evaluating this density and its gradients
with respect to the parameters and data. The model can be
specified directly in \Stan using the prior, latent-data model,
and privacy-mechanism likelihood, as illustrated in
Appendix~\ref{app:stan_impl}. We also consider a custom HMC implementation
for a Gaussian location model in Appendix~\ref{app:custom_hmc}.

An important distinction is that transformations used by the privacy
mechanism need not restrict the support of the latent data. In
particular, clamping enters through the released statistic and its
likelihood, as described below.

\begin{remark}[Clamping and gradient computation]
Clamping is often applied in privacy mechanisms when computing the released statistic, while the
latent data are sampled on their original, unclamped support.
For $c_C(x)=\min\{C,\max\{-C,x\}\}$, its derivative is
\[
c_C'(x)=\mathbb{I}\{-C<x<C\},
\qquad x\neq\pm C.
\]
When the remaining model components are differentiable, gradients
of the privacy-mechanism log-likelihood can therefore be computed
almost everywhere using the chain rule. Nevertheless, clamping introduces ``kinks'' in the log-posterior, which can affect numerical
integration and sampling efficiency, making it important to assess HMC diagnostics.
\end{remark}

\subsection{Privacy noise and posterior geometry}

The efficiency of sampling from $p(\theta,x\mid s_{\mathrm{dp}})$
depends on both the hierarchical model and the informativeness of
the privatized release. Before observing $s_{\mathrm{dp}}$, the joint
distribution $p(\theta,x)=p(\theta)p(x\mid\theta)$ can exhibit strong
dependence. For example, in a Gaussian location model, changes in
$\theta$ shift the distribution of the latent observations.

When privacy noise is large, the release likelihood
$p(s_{\mathrm{dp}}\mid x)$ provides relatively little information
about $x$, allowing the posterior to retain much of this hierarchical
dependence. With smaller privacy noise, the release more tightly
constrains the latent data and can localize the posterior to a region
where dependence is less pronounced, as illustrated in
Figure~\ref{fig:posterior_concentration}. This effect is model- and
mechanism-dependent: an informative release need not weaken every
form of posterior dependence.

This strong dependence between the latent data and model parameters under large privacy noise helps explain the Gibbs sampling bottleneck discussed
in Section~\ref{sec:background_mcmc}. When parameters and latent data
are strongly dependent, conditional updates make limited progress
along the elongated joint posterior as shown in Figure~\ref{fig:posterior_concentration}. This interpretation complements
the conditional-scale explanation of \citet{eng2024dapper}: updates
of $\theta$ conditional on $x$ can be much narrower than the marginal
private posterior they must explore. Our experiments exhibit
particularly slow Gibbs mixing under strong privacy, consistent
with this limitation.

Joint HMC updates can move along directions involving both parameters
and latent data, but their efficiency still depends on the geometry
of the augmented posterior. In particular, automatic tuning in \Stan
does not remove all difficulties arising from nonlinear dependence
or varying curvature. We therefore next examine how centered and
non-centered parameterizations interact with the informativeness
of the privatized release.

\begin{figure}[t]
\centering
\includegraphics[width=1\textwidth]{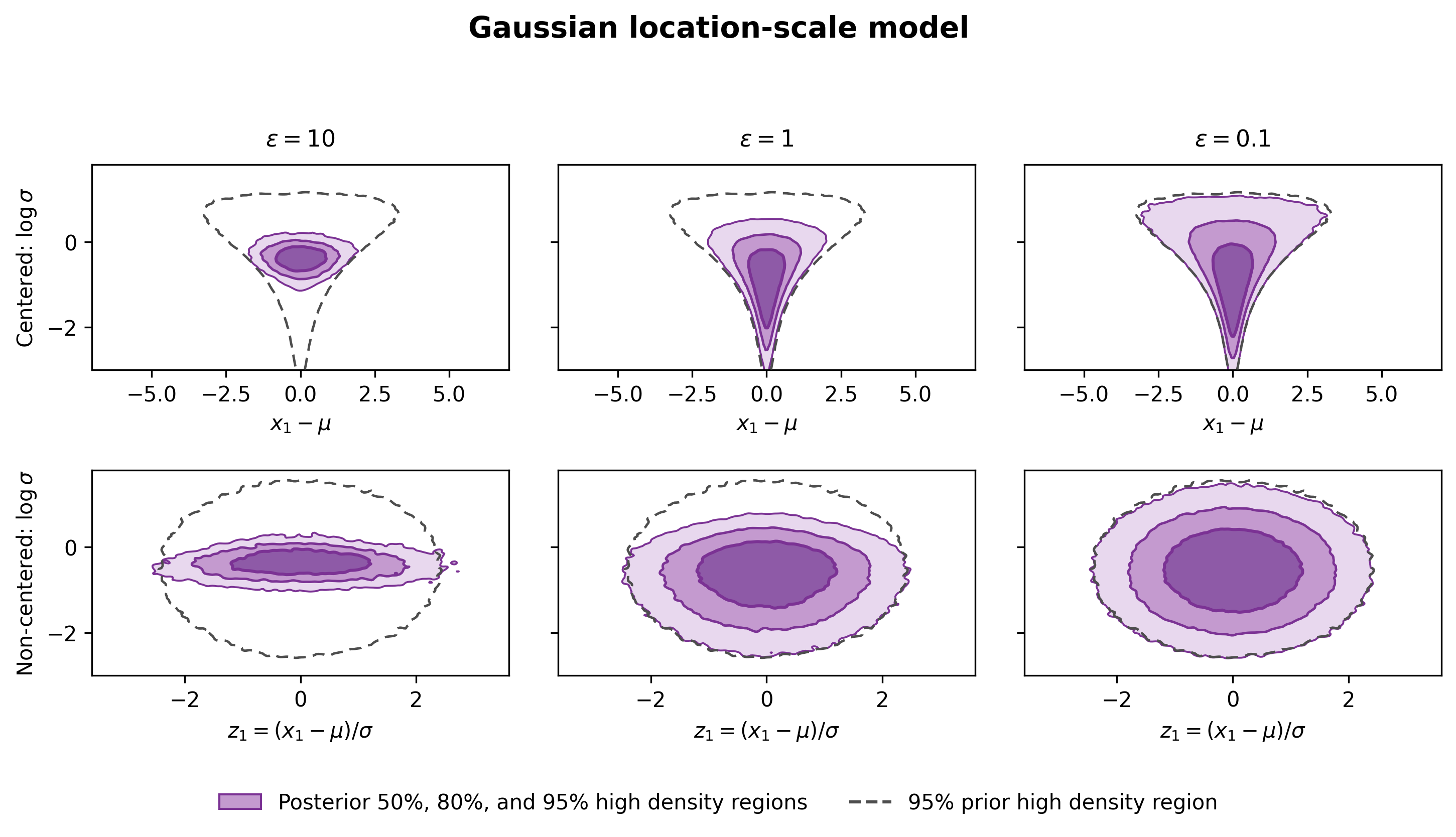}
\caption{Marginal posterior geometry for the Gaussian location-scale model
$x_i\mid\mu,\sigma\sim\mathcal{N}(\mu,\sigma^2)$ under centered and non-centered parameterization, with independent
priors $\mu\sim\mathcal{N}(0,1)$ and
$\log\sigma\sim\mathcal{N}(-0.5,0.85^2)$.
We use $n=20$ observations generated with $\mu=0.4$
and $\sigma=0.7$, and jointly release the first two
empirical moments after clamping each observation to $[-1.5,1.5]$.
Gaussian noise is analytically calibrated with
$\delta=n^{-2}$, and the indicated $\epsilon$. Purple contours show estimated 50\%, 80\%, and 95\%
marginal posterior high-density regions; dashed contours show
the 95\% prior region.}
\label{fig:gaussian_center_noncenter}
\end{figure}

\subsection{Centered vs. non-centered parameterization under privacy in hierarchical models}
\label{sec:privacy_parameterization}
Centered and non-centered parameterizations are two commonly used parameterizations in MCMC algorithms \citep{papaspiliopoulos2003noncentered, papaspiliopoulos2007general}, and here we examine how they affect the private posterior distribution. The centered parameterization is simply the canonical parameterization of a given model $p(\theta,x\mid s_{\mathrm{dp}})$, while a non-centered parameterization can be constructed by expressing the latent data as
\begin{equation}
    x=T(\theta,z),
\qquad z\sim p(z).
\label{eq:generating_eq}
\end{equation}
Here the distribution \(p(z)\) does not depend on \(\theta\), and \(T(\theta,z)\) has the required distribution of \(x\mid\theta\). For example, the Gaussian model \(x_i\mid\mu,\sigma\sim N(\mu,\sigma^2)\) admits the representation \(x_i=\mu+\sigma z_i\), with \(z_i\overset{\mathrm{iid}}{\sim}N(0,1)\). This construction is widely used across statistical methodology: in hierarchical Bayesian computation, it yields a non-centered parameterization \citep{papaspiliopoulos2007general}; the same underlying representation is used in the reparameterization trick for variational inference \citep{kingma2014autoencoding}, and in generating-equation approaches to fiducial inference and co-sufficient sampling \citep{hannig2009generalized, lindqvist2005monte,awan2025one}. \citet{awan2025simulation} discuss these connections in the context of simulation-based inference for privatized data.

For our augmented posterior, the non-centered parameterization yields
\[
p(\theta,z\mid s_{\mathrm{dp}})
\propto
p\!\left(s_{\mathrm{dp}}\mid T(\theta,z)\right)
p(z)p(\theta).
\]
Thus, before conditioning on the privatized release, the auxiliary variables and model parameters are independent; their posterior dependence arises through the private-release likelihood. This changes the coordinates used for computation while preserving the marginal posterior distribution of \(\theta\).

The non-centered parameterization is known to be particularly effective for HMC in removing a prevalent pathology in Bayesian hierarchical models \citep{betancourt2015hamiltonian}, where the hierarchical structure reveals a funnel-shaped geometry. We illustrate this pathology and its interaction with varying levels of privacy protection in Figure~\ref{fig:gaussian_center_noncenter}, where we consider a Gaussian location-scale model with unknown mean and variance. Specifically,  $x_i\mid\mu,\sigma^2\sim N(\mu, \sigma^2),$ and we plot the marginal privatized posterior of a single data point and the log of the variance parameter. We see in the figure that the marginal posterior in the centered parameterization reveals a funnel shape, in which a narrow but high density region lies below a wide and low density region. We also observe that as the privacy noise increases, the private-release likelihood becomes less informative, and the posterior increasingly inherits the funnel-shaped geometry of the prior in the centered parameterization. These dramatic changes in curvature pose a significant challenge for HMC, making it hard to select a single step size or mass matrix that allows the sampler to efficiently explore both the narrow and wide regions of the funnel. In contrast, the non-centered parameterization removes the dependence from the variables being sampled, so that the sampler simply navigates a posterior over approximately independent variables. 

HMC particularly benefits from non-centered parametrizations because it does not require conjugate conditionals and can jointly update the transformed parameters and latent variables. By contrast, the Metropolis-within-Gibbs sampler of \citet{ju2022data} relies on conjugate updates for the conditional block update \(\theta\mid x\). After writing \(x_i= T(\theta,z_i)\), the conditional distribution becomes $p(\theta\mid z,s_{\mathrm{dp}})
\propto
p\!\left(s_{\mathrm{dp}}\mid T(\theta,z)\right)
p(\theta)$, which is generally non-conjugate. A non-centered Gibbs implementation would therefore require additional Metropolis--Hastings updates, offsetting the geometric benefit of non-centering. Figure~\ref{fig:gaussian_center_noncenter} and our simulation results consequently show that non-centering is especially beneficial when combined with HMC. 

\subsection{Computational cost and complexity analysis}
We consider the computational cost of HMC on privatized data as the number of latent observations
$n$ increases, holding the dimension of the model parameters fixed.
For the models and privacy mechanisms considered here, evaluating
the augmented log-posterior and its gradient requires $O(n)$
operations. Multiplying the current state by the pre-computed mass matrix further costs $O(n^2)$ in the case of a dense mass matrix, while a diagonal mass matrix would reduce this cost to $O(n)$. An HMC proposal using $L$ leapfrog steps therefore
requires $O(Ln^2)$ computation time in the case of using a dense mass matrix, or $O(Ln)$ in the common practice of using the diagonal mass matrix adapted by \Stan.  

For comparison, the method of \citet{ju2022data} permits an $O(n)$ sweep of latent-data updates, with the total sweep cost also depending on the parameter update. This runtime also requires the privacy mechanism to be record-additive, a property which holds for many, but not all mechanisms. Although HMC with a diagonal mass matrix has the same linear
scaling in $n$ for fixed $L$, each proposal requires multiple gradient
evaluations and therefore generally incurs greater computational
overhead. Its practical advantage depends on whether improved
posterior exploration compensates for this additional cost.

We assess this tradeoff using effective sample size (ESS) and
ESS/second \citep{betancourt2017conceptual}. ESS summarizes the
information in correlated MCMC draws in terms of an equivalent number
of independent draws, while ESS/second accounts for the time
required to obtain them. We therefore use ESS/second as our
primary measure of computational efficiency in our experiments, and report ESS separately
to help distinguish mixing performance from computational cost.

\section{Simulations}
\label{sec:simulations}
In this section, we give simulation results for Bayesian inference from privatized data on a few commonly studied models of varying complexity \citep{ju2022data, awan2025simulation, wang2025optimal} to demonstrate the performance of our methodology. We begin with a Gaussian location-scale model, then proceed to hierarchical linear regression and logistic regression via objective perturbation. 

For each simulation, we vary the privacy budget $\epsilon\in\{0.1,1,10\}$ and dataset size $n\in\{100,500,1000,2000\},$ with fixed $\delta=n^{-2}$. We also vary a parameter that reflects the relative informativeness of the data for the parameter to study the effect of correlation as depicted in Figure~\ref{fig:posterior_concentration}. For logistic regression, we vary the prior variance as a proxy for this measurement. We report the ESS/second \citep{betancourt2017conceptual} averaged across ten replications for each setting. In each replicate, we generate new data, a new privatized output, and run new MCMC chains. We also report the ESS results for the same experiments in section~\ref{app:additional_sim} of the appendix. For all of our experiments, we use the clamp function \(\operatorname{clamp}(x,C)=\max(-C,\min(C,x))\) with $C=1$, and compare HMC in both centered and non-centered parameterization with the Metropolis-within-Gibbs sampler of \citep{ju2022data}. For the Gaussian location-scale model and hierarchical linear regression, we also compare the performance of non-centered parameterization for the Metropolis-within-Gibbs sampler, and highlight that it is unable to significantly benefit from this parameterization, unlike \Stan. 

\subsection{Gaussian model}
\label{subsec:gaussian_simulation}
We consider the hierarchical Gaussian model $\mu \sim N(0,s_0^2), 
\sigma^2 \sim \operatorname{InvGamma}(a,b),
x_i\mid\mu,\sigma^2\sim N(\mu,\sigma^2),$
where the inverse-gamma distribution is parameterized so that
\(\mathbb{E}[\sigma^2]=b/(a-1)\). Let
\(u_i=\operatorname{clamp}(x_i,C)\). We jointly release the
clamped first and second empirical moments, $s_{\mathrm{dp}}
=
\begin{pmatrix}
n^{-1}\sum_{i=1}^n u_i\\[1mm]
n^{-1}\sum_{i=1}^n u_i^2
\end{pmatrix}
+Z,
Z\sim N_2(0,\sigma_{\mathrm{dp}}^2I_2).$ We use the joint sensitivity bound $\Delta_2
=
\frac{\sqrt{4C^2+C^4}}{n}$ and select $\sigma_{\mathrm{dp}}$ to satisfy $(\epsilon,\delta)$-DP. We set \(s_0^2=1\) and \(a=3\), with
\(b=(a-1)rs_0^2\), where $r=\frac{\mathbb{E}[\sigma^2]}{s_0^2}
\in\{0.001,0.01,0.1,1,10\}$. Smaller values of $r$ reflect high levels of informativeness of the data for $\mu$. Increasing $r$ also corresponds to moving from the regime depicted on the left column to the right column in Figure~\ref{fig:posterior_concentration}. 

For each replicate, we generate
\(\mu\sim N(0,s_0^2)\) and
\(\sigma^{2}=\mathbb{E}[\sigma^2]=rs_0^2\). Each sampler is run for
\(5{,}000\) iterations, including \(1{,}000\) warm-up iterations. We focus on inference for $\mu$ in this simulation and report ESS/second for \(\mu\). For this experiment, we compare centered and non-centered parameterizations for both samplers.  Since non-centering removes conjugacy, we use 5 sequential Metropolis--Hastings proposals
for each of the parameters per iteration for the Gibbs sampler to improve
exploration of their conditional distributions. The centered model samples the
latent observations \(x_i\) directly, whereas the non-centered model uses $x_i=\mu+\sigma z_i,
z_i\sim N(0,1).$
Both parameterizations target the same augmented posterior.

\begin{figure}[t]
\centering
\includegraphics[width=1\textwidth]{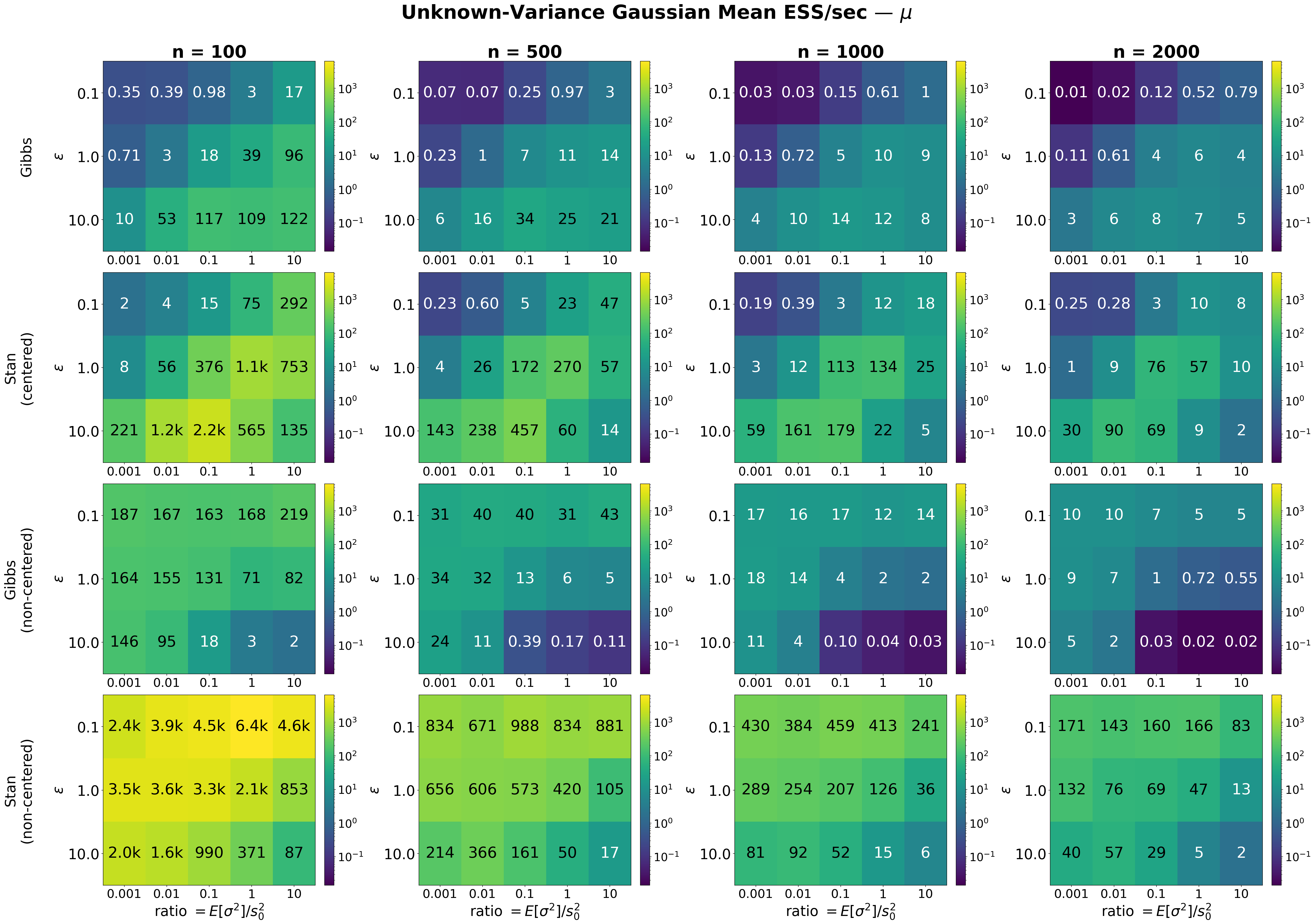}
\caption{ESS/second for $\mu$ using the Gibbs sampler compared to \Stan under both centered and non-centered parameterizations for the Gaussian model with unknown variance, with varying $\epsilon$, $\frac{\mathbb{E}[\sigma^2]}{s_0^2}$, and $n$.}
\label{fig:gaussian_ess_sec}
\end{figure}

Figure~\ref{fig:gaussian_ess_sec} shows that \Stan improves
ESS/second over Gibbs within each parameterization, with the largest
overall gains achieved by non-centered \Stan under strong privacy protection.
For example, at $n=100$, $\epsilon=0.1$, and $r=0.001$, centered Gibbs,
centered \Stan, non-centered Gibbs, and non-centered \Stan achieve
approximately $0.35$, $2$, $187$, and $2{,}400$ ESS/second, respectively. As $\epsilon$ and $r$ increase, centered methods become more
competitive, while non-centered Gibbs deteriorates sharply. The ESS results in Figure~\ref{fig:gaussian_ess} in~\ref{app:additional_sim} further show that centered and non-centered Gibbs each dominate in different regimes in mixing efficiency. We illustrate the geometry of the sampler in centered and non-centered parameterizations in Figure~\ref{fig:gaussian_gibbs_geometry} in~\ref{app:gaussian_gibbs_geometry} to highlight this phenomonan. 

Non-centered \Stan is more robust in mixing efficiency; the ESS results in the appendix show that non-centered \Stan maintains ESS values in the thousands across
the grid, but its overall computational cost can greatly increase in restrictive regimes when privacy noise is small. Our results also show that while the non-centered Gibbs is able to achieve ESS on the same order of magnitude as non-centered \Stan in the strong privacy noise regime, the additional computational cost of the Metropolis Hastings proposals outweighs this benefit, making it an order of magnitude less computationally efficient overall in ESS/second than \Stan.

\subsection{Linear regression}
\label{subsec:linreg}
In this section, we study a linear regression problem under the setting of sufficient statistic perturbation. We use the same sufficient statistics and model as in \citet{awan2024unknownsamplesize}. Specifically, we consider a hierarchical Bayesian linear regression model with two predictors, where \(x_i\mid\mu,\Phi\sim\mathcal{N}_2(\mu,\Phi^{-1})\) and \(y_i\mid x_i,\beta,\tau\sim\mathcal{N}((1,x_i^\top)\beta,\tau^{-1})\). Data were generated using \(\beta=(0,-1,1)^\top\), \(\mu=(-1,1)^\top\), \(\Phi=I_2\), and \(\sigma^2=\tau^{-1}\in\{10,1,0.1,0.01\}\). We used the priors \(\beta\mid\tau\sim\mathcal{N}_3(0,\tau^{-1}I_3)\), \(\tau\sim\operatorname{Gamma}(1,1)\) under the shape--rate parameterization, \(\mu\sim\mathcal{N}_2(0,I_2)\), and \(\Phi\sim\operatorname{Wishart}_2(2,I_2)\). These are conjugate priors chosen to benefit the Gibbs sampler. The model parameters are $(\beta,\tau,\mu,\Phi).$ The target posterior for data augmentation is then 
\[
p(\beta,\tau,\mu,\Phi, X, y\mid s_{\mathrm{dp}})
\propto
p(s_{\mathrm{dp}}\mid X,y)\,
p(y\mid X,\beta, \tau)\,
p(X\mid \mu,\Phi)
\,p(\beta\mid\tau)\,p(\tau)\,p(\mu)\,p(\Phi).
\]

Covariates and outcomes were coordinate-wise clamped to \([-1,1]\), and used to construct the nine-dimensional statistic consisting of \(X^\top Y\), \(Y^\top Y\), and the upper-triangular entries of \(X^\top X\). We released \(s_{\mathrm{dp}}=s+Z\), where \(Z\sim\mathcal{N}_9(0,\sigma_{\mathrm{dp}}^2I_9)\), and \(\sigma_{\mathrm{dp}}\) once again selected to satisfy $(\epsilon,\delta)$-DP, where we calculated the sensitivity as $2\sqrt{9}=6$ since each record contributes a nine-dimensional vector whose entries have absolute value at most one. We varied \(\sigma^2\in\{10,1,0.1,0.01\}\) and performed 5000 sampling iterations after 1000 burn-in iterations. We used 20 sequential Metropolis--Hastings proposals
for each of the parameters per iteration for the non-centered Gibbs sampler. 

\begin{figure*}[t]
\centering
\includegraphics[width=1\textwidth]{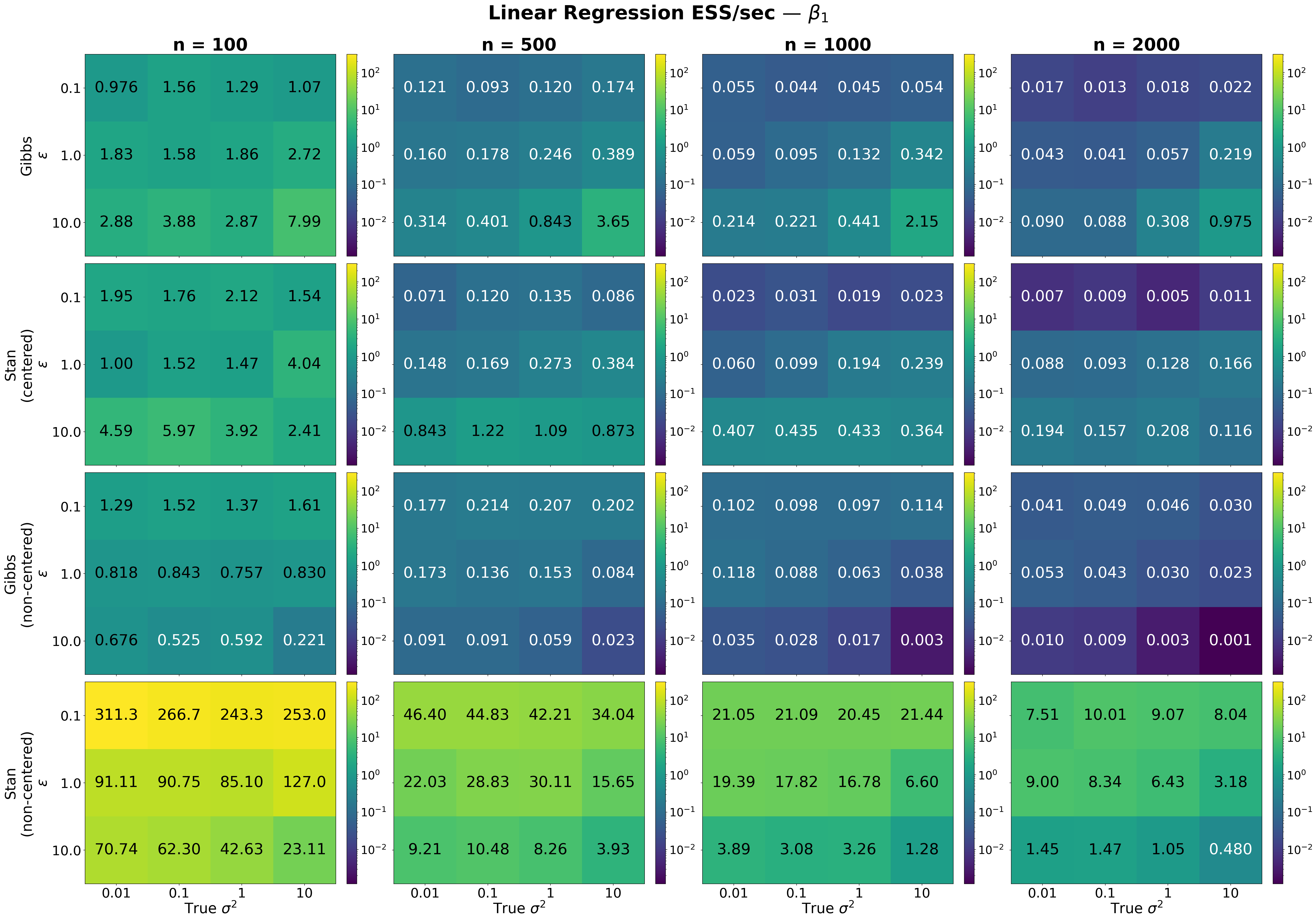}
\caption{ESS/second for $\beta_1$ using the Gibbs sampler compared to \Stan under the linear regression model, with varying $\epsilon$, $\sigma_\star^2$, and $n$.}
\label{fig:linreg_stan_gibbs_ess_sec}
\end{figure*}

Figure~\ref{fig:linreg_stan_gibbs_ess_sec} shows that centered
\Stan offers limited improvement in ESS/second over centered Gibbs,
and can be slower at larger $n$. Non-centering, described in
Appendix~\ref{ap:linreg_noncenter}, substantially improves \Stan, outperforming centered \Stan throughout the tested grid, and gives particularly large improvements under strong privacy protection. At $n=100$, $\epsilon=0.1$, and true $\sigma^2=1.0$,
non-centered \Stan achieves approximately $243$ ESS/second,
compared with $1.29$ for centered Gibbs, $2.12$ for centered
\Stan, and $1.37$ for non-centered Gibbs---gains of approximately
$189$, $115$, and $178$ times, respectively. Although Figure~\ref{fig:linreg_stan_gibbs_ess} in Appendix~\ref{app:additional_sim} shows that non-centering also substantially increases Gibbs ESS,
the cost of its repeated Metropolis updates largely offsets this
benefit, making it comparable to or worse than the centered Gibbs in ESS/second. 

\subsection{Logistic regression}
\label{subsec:logreg}
We finally consider Bayesian inference for logistic regression via
objective perturbation, with one scalar covariate and an intercept,
so that $\beta=(\beta_0,\beta_1)^\top\in\mathbb{R}^2$.
We specify independent priors
$\beta\sim\mathcal{N}_2(0,s_0^2I_2)$,
$m_x\sim\operatorname{Beta}(2,2)$, and
$\log\kappa_x\sim\mathcal{N}(\log 10,1)$.
The covariates then follow the hierarchical model
$u_i\mid m_x,\kappa_x\overset{\mathrm{iid}}{\sim}
\operatorname{Beta}(m_x\kappa_x,(1-m_x)\kappa_x)$, chosen so that $m_x$ and $\kappa_x$ control the location and scale of the model respectively, and we 
set $x_i=2u_i-1\in[-1,1]$.
Writing $z_i=(1,x_i)^\top$, the responses are conditionally
independent with
$y_i\mid x_i,\beta\sim\operatorname{Bernoulli}
(\operatorname{logit}^{-1}(z_i^\top\beta))$.

We allocated $90\%$ of the privacy budget $\epsilon$ to objective
perturbation and the remaining $10\%$ to releasing the first two
covariate moments. For objective perturbation, we calibrated the
regularization and noise scales following \citet{kifer2012private}; full calibration details are provided in~\ref{app:logreg_privacy_calibration}.

We generated $V\sim\mathcal{N}_2(0,\sigma_V^2I_2)$ and released
$\widetilde{\beta}
=\arg\min_{\beta\in\mathbb{R}^2}
\{\sum_{i=1}^n[\log(1+\exp(z_i^\top\beta))
-y_i z_i^\top\beta]
+\frac{\gamma}{2}\lVert\beta\rVert_2^2+V^\top\beta\}$
\citep{kifer2012private} as well as $(n^{-1}\sum_i u_i,n^{-1}\sum_i u_i^2)$
with additive $K$-norm noise \citep{hardt2010geometry, awan2021structure},
using the joint sensitivity body of $u\mapsto(u,u^2)$, the details of which can be found in appendix B.3 in \citep{awan2025simulation}.
Only $\widetilde{\beta}$ and the two privatized moments were observed by
the posterior sampler; the regression coefficients,
covariate-distribution parameters, covariates, and responses were treated
as unknown. The full derivation of the likelihood of the released $\tilde{\beta}$ can be found in~\ref{app:objective_perturbation_posterior}. For each replication, the sampler was run for 10,000 iterations with the first 5,000 discarded as burn-in. We vary $s_0^2\in\{0.1,0.5,1,2,5\}.$

\begin{figure*}[t]
\centering
\includegraphics[width=1\textwidth]{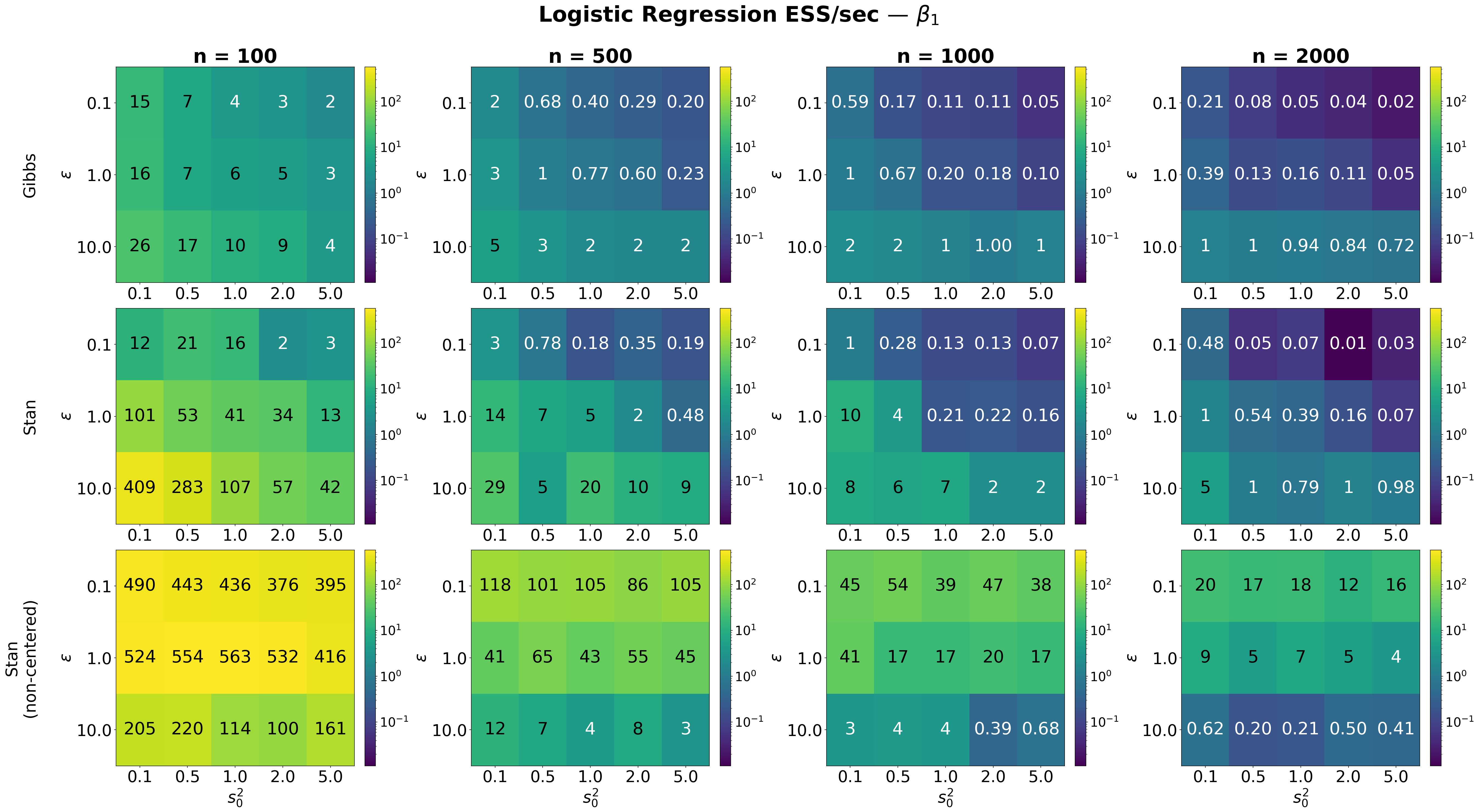}
\caption{ESS/second for $\beta_1$ using \Stan compared to Gibbs sampler for objective perturbation for logistic regression model, with varying $\epsilon$, $s_0^2$, and $n$.}
\label{fig:logreg_ess_sec}
\end{figure*}

Because HMC doesn't support discrete variables, we introduce a continuous relaxation to the inferential model $y_i\mid x_i,\beta
\sim N\!\left(
\pi_i,\;\pi_i(1-\pi_i)+10^{-6}
\right),
\pi_i=\operatorname{logit}^{-1}(z_i^\top\beta).$
This Gaussian relaxation matches the conditional Bernoulli
mean and, up to a small numerical stabilizer, its variance. The private releases themselves are generated from the
original binary responses; the relaxation is used only
for posterior computation. On the other hand, the Gibbs sampler is able to sample from the exact private posterior. 

We study the effect of the continuous relaxation approximation in section~\ref{sec:continuous_relaxation}, where we compare a Gibbs sampler that targets the exact posterior distribution and another Gibbs sampler that uses the continuous relaxation of the $y$ variables. We observe that differences incurred by the continuous relaxation approach to the exact sampler are negligible in the settings considered in this experiment. 

Figure~\ref{fig:logreg_ess_sec} compares the ESS/second for $\beta_1$
across Gibbs, centered \Stan, and non-centered \Stan. Because the
conditional distribution of $\beta$ is non-conjugate, we use
100 sequential Metropolis--Hastings proposals per $\beta$ update for the Gibbs sampler
to improve conditional exploration. Centered \Stan generally improves
on Gibbs, but both remain inefficient under strong privacy protection, particularly
as $n$ and $s_0^2$ increase. Non-centering, described
in Appendix~\ref{app:objective_perturbation_posterior}, provides
substantial gains in this regime. For example, at $n=500$,
$\epsilon=0.1$, and $s_0^2=1$, non-centered \Stan achieves approximately
105 ESS/second, compared with $0.40$ for Gibbs and $0.18$ for
centered \Stan, improvements of approximately 260 and 580 times,
respectively. These gains diminish as $\epsilon$ increases, and
centered \Stan often becomes more efficient at $\epsilon=10$.
Although non-centered \Stan maintains ESS values in the thousands
throughout the grid, its ESS/second decreases substantially with $n$,
illustrating the growing computational cost of posterior exploration.

\begin{remark}
    Although it is not an additive noise mechanism, it is easy to verify that objective perturbation is record-additive as required for the Metropolis-within-Gibbs sampler of \citet{ju2022data}. 
\end{remark}

\section{Discussion and future work}
In this work, we proposed HMC for data augmentation MCMC Bayesian inference from
privatized data implemented using \Stan. Across our experiments, joint HMC updates alleviate
the slow exploration caused by dependence between model parameters
and latent data under Gibbs sampling. We further showed that
non-centered parameterizations can substantially improve HMC mixing
under challenging posterior geometry, with the most gains achieved in the high privacy noise regime. The Gibbs sampler benefits
less directly from these transformations because they can eliminate
the conjugate conditional distributions that make its updates
efficient. We thus recommend using \Stan with non-centered parameterization for Bayesian inference from privatized data under mild to strong privacy guarantees. 

From our experiments, it also appears that the advantage of non-centering diminishes as the privacy release becomes
more informative. Although non-centering reduces hierarchical dependence,
the release likelihood could potentially introduce dependence between model parameters
and the non-centered variables used to reconstruct the latent data. Centered
coordinates may therefore become more favorable under weaker privacy protection. 

Several limitations motivate further work. Standard HMC requires
continuous sampling variables, restricting its direct application
to models with discrete latent data. Our logistic-regression
experiments address this limitation through a continuous relaxation,
but the asymptotic validity of the resulting approximation remains
to be established. Developing methods that retain the discrete
model while enabling efficient joint exploration is an important
direction.

Scalability also remains an open question. Our experiments examine
a range of dataset sizes, but models with high-dimensional parameters
and/or large sample sizes pose substantially greater computational
challenges. Methods such as \citet{bernstein2019differentially, kulkarni2021differentially} augment the private posterior with a confidential sufficient statistic instead of the full confidential dataset for structured models such as exponential families and linear regression, using an approximation for the summary statistic distribution. While they offer a computationally efficient alternative for these models, extending these approximations to more general models, and
understanding when they provide an effective alternative to full
data augmentation, warrant further investigation.

Finally, joint HMC updates can be combined with the alternating
updates of \citet{ju2022data}. For example, a hybrid sampler could
jointly update strongly dependent subsets of the parameters and
latent data using HMC, while retaining Gibbs or Metropolis-within-Gibbs
updates for the remaining variables. Such combinations could address
the dominant dependence while preserving convenient conditional
updates elsewhere in the model. Similarly, centered parameterizations can also be interleaved with non-centered parameterizations \citep{yu2011center} to yield a further potential boost in efficiency. 

\FloatBarrier

\medskip

{
\small

\bibliographystyle{tmlr}
\bibliography{references}

}


\appendix

\section{Appendix}

\subsection{Gibbs details}
The Metropolis-within-Gibbs sampler of \citet{ju2022data} works by alternating updates of 
\[
    x_i^{(t+1)}
    \sim p\!\left(x_i\mid\theta^{(t)}, x_{-i}, s_{\mathrm{dp}}\right) \text{for }i=1\dots n, 
    \qquad
    \theta^{(t+1)}
    \sim p\!\left(\theta\mid x^{(t+1)}\right)
\]
where $x^{(t+1)}$ is updated one component at a time conditional on all the other components for $i = 1,\dots,n$.

Under standard regularity conditions, this chain has \eqref{eq:augmented} as its stationary distribution. In order to sample from $x_i^{(t+1)}\sim p\!\left(x_i\mid\theta^{(t)}, x_{-i}, s_{\mathrm{dp}}\right)$, \citet{ju2022data} use a Metropolis-Hastings proposal by proposing $x_i^*\sim p(x_i\mid\theta)$ and rejecting according to the ratio of the mechanism $\frac{p(s_{\mathrm{dp}}\mid x^*)}{p(s_{\mathrm{dp}}\mid x)}$. While they maintain good local Metropolis-Hastings acceptance rates to deal with coupling between the $x_i's$, they do not address the issue of coupling between $\theta$ and $x$ which can lead to further issues with mixing. A toy example in \citet{eng2024dapper} demonstrates that a smaller privacy budget creates greater issues with mixing.

\subsection{HMC details}
\label{app:hmc}

Standard Markov Chain Monte Carlo (MCMC) methods, such as the Random Walk Metropolis-Hastings algorithm, often struggle in high-dimensional settings due to the curse of dimensionality. In these spaces, random walks tend to explore the target distribution inefficiently, resulting in high autocorrelation and slow convergence to the stationary distribution \citep{brooks2011handbook}.

Hamiltonian Monte Carlo (HMC) addresses these limitations by augmenting the parameter space with auxiliary momentum variables and utilizing the gradient of the target density to guide the Markov chain \citep{duane1987hybrid}. Let $\eta \in \mathbb{R}^d$ be the parameters of interest with a target distribution $p(\eta)$. HMC introduces a momentum vector $r \in \mathbb{R}^d$, typically sampled from $r \sim \mathcal{N}(0, M)$, where $M$ is a mass matrix. Intuitively, the mass matrix $M$ acts as a "tuner" for the geometry of the parameter space and determines how much ``momentum" is required to move in that direction. The system is then governed by the Hamiltonian function:

\begin{equation}
    H(\eta, r) = U(\eta) + K(r)
\end{equation}

where $U(\eta) = -\log p(\eta)$ represents the potential energy and $K(r) = \frac{1}{2}r^\top M^{-1} r$ represents the kinetic energy. The evolution of the state $(\eta, r)$ over time $t$ is determined by Hamilton's equations:

\begin{equation}
    \frac{d\eta}{dt} = \frac{\partial H}{\partial r} = M^{-1}r, \quad \frac{dr}{dt} = -\frac{\partial H}{\partial \eta} = -\nabla U(\eta)
\end{equation}

In practice, these continuous dynamics are discretized using the \textit{Leapfrog Integrator}, a volume-preserving and reversible numerical scheme. A single Leapfrog step with step size $\tau$ is defined as:
\begin{align}
    r_{t + \tau/2} &= r_t - \frac{\tau}{2} \nabla U(\eta_t) \\
    \eta_{t + \tau} &= \eta_t + \tau M^{-1} r_{t + \tau/2} \\
    r_{t + \tau} &= r_{t + \tau/2} - \frac{\tau}{2} \nabla U(\eta_{t + \tau})
\end{align}
By alternating these coherent trajectories with a Metropolis acceptance step, HMC can perform long-distance moves in the parameter space while maintaining a high acceptance probability, significantly outperforming random walk methods in complex, high-dimensional posteriors \citep{neal2011mcmc, betancourt2017conceptual}.

\subsection{Implementing HMC for Bayesian inference from privatized data in \Stan}
\label{app:stan_impl}

Our approach can be implemented in \Stan\ by declaring both the
model parameters and the unobserved confidential data as unknown
variables, and adding the privacy-mechanism likelihood to the
model specification. \Stan\ then automatically differentiates the
resulting log density and jointly samples the augmented posterior
using NUTS \citep{carpenter2017stan, hoffman2014no}.

For illustration, consider a simplified version of our hierarchical
linear-regression experiment with one predictor:
\[
x_i \mid \mu,\phi \sim N(\mu,\phi^{-1}),
\qquad
y_i \mid x_i,\beta,\tau
\sim N(\beta_0+\beta_1x_i,\tau^{-1}).
\]
We use the priors
\[
\tau\sim\operatorname{Gamma}(1,1),
\qquad
\beta\mid\tau\sim N_2(0,\tau^{-1}I_2),
\qquad
\mu\sim N(0,1),
\qquad
\phi\sim\operatorname{Gamma}(1/2,1/2),
\]
where Gamma distributions use the shape--rate convention.
These are the one-predictor specialization of the priors used
in our simulation, with the Wishart prior on predictor precision
reducing to a Gamma distribution.

Let $\tilde{x}_i=\operatorname{clamp}(x_i,C)/C$ and
$\tilde{y}_i=\operatorname{clamp}(y_i,C)/C$. The released vector is
\[
s_{\mathrm{dp}}\mid x,y
\sim N_5\!\left(s(x,y),\sigma_{\mathrm{dp}}^2I_5\right),
\qquad
s(x,y)=
\begin{pmatrix}
\sum_i\tilde{y}_i\\
\sum_i\tilde{x}_i\tilde{y}_i\\
\sum_i\tilde{y}_i^2\\
\sum_i\tilde{x}_i\\
\sum_i\tilde{x}_i^2
\end{pmatrix}.
\]
Here $n$ is public, and $C>0$ and $\sigma_{\mathrm{dp}}>0$
are supplied as data, with the latter calibrated to the joint
sensitivity of the released vector. The following program
implements the centered augmented posterior.

\begin{verbatim}
data {
  int<lower=1> n;
  vector[5] sdp;
  real<lower=0> C;
  real<lower=0> sigma_dp;
}
parameters {
  vector[2] beta;
  real<lower=0> tau;
  real mu;
  real<lower=0> phi;
  vector[n] x;
  vector[n] y;
}
model {
  vector[n] xc;
  vector[n] yc;
  vector[5] s;

  // Prior and confidential-data model
  tau ~ gamma(1, 1);
  beta ~ normal(0, inv_sqrt(tau));
  mu ~ normal(0, 1);
  phi ~ gamma(0.5, 0.5);

  x ~ normal(mu, inv_sqrt(phi));
  y ~ normal(beta[1] + beta[2] * x, inv_sqrt(tau));

  // Reconstruct the statistics used by the mechanism
  for (i in 1:n) {
    xc[i] = fmin(C, fmax(-C, x[i])) / C;
    yc[i] = fmin(C, fmax(-C, y[i])) / C;
  }
  s[1] = sum(yc);
  s[2] = dot_product(xc, yc);
  s[3] = dot_self(yc);
  s[4] = sum(xc);
  s[5] = dot_self(xc);

  // Likelihood of the observed private release
  sdp ~ normal(s, sigma_dp);
}
\end{verbatim}

The confidential predictors and responses appear in the
\texttt{parameters} block rather than the \texttt{data} block.
The final sampling statement contributes the privacy likelihood;
it does not generate a new release or consume additional privacy
budget. Clamping is applied only when reconstructing the released
statistics, while the latent data retain their original Gaussian
support. The resulting log density is continuous but has gradient
discontinuities at the clamping thresholds, so sampling diagnostics
remain important.



\subsection{Custom HMC implementation}
\label{app:custom_hmc}

We also considered a hand-tuned HMC for a simple Gaussian location model simulation study with known variance. In this simulation study, we consider a model where the parameters of interest $\theta \sim N(0, \sigma_0^2)$, confidential data $x_i\mid\theta\sim N(\theta, \sigma_x^2)$, and the released privatized statistic $s_{DP} = \frac{1}{n}\sum\limits_{i=1}^{n}\text{clamp}(x_i, C) + Z$ for $Z \sim N(0, \sigma_{dp}^2)$ where $\text{clamp}(x, C) = \max(-C, \min(C, x))$. The privacy noise scale $\sigma_{dp}$ is chosen to satisfy $(\epsilon, \delta)$-DP. For our parameter settings, we set $C=1.0, \sigma_0 = 1.0$, and we vary $\epsilon$ in $\{0.1, 0.3, 1, 3, 10\}$, $n$ in $\{100, 500, 1000\}$ and the ratio of $\sigma_x^2/\sigma_0^2$ in $\{0.01, 0.1, 0.5, 1, 2, 5, 10\}$. We choose the negative Hessian evaluated at the MAP estimate of the log-joint posterior for the mass matrix $M$, step size of 0.03 and leapfrog step $L=20$. We perform 10 MCMC runs for each such parameter setting combination for 5000 iterations per run and record ESS/second  for each setting.
\begin{figure}[t]
\centering
\includegraphics[width=1\textwidth]{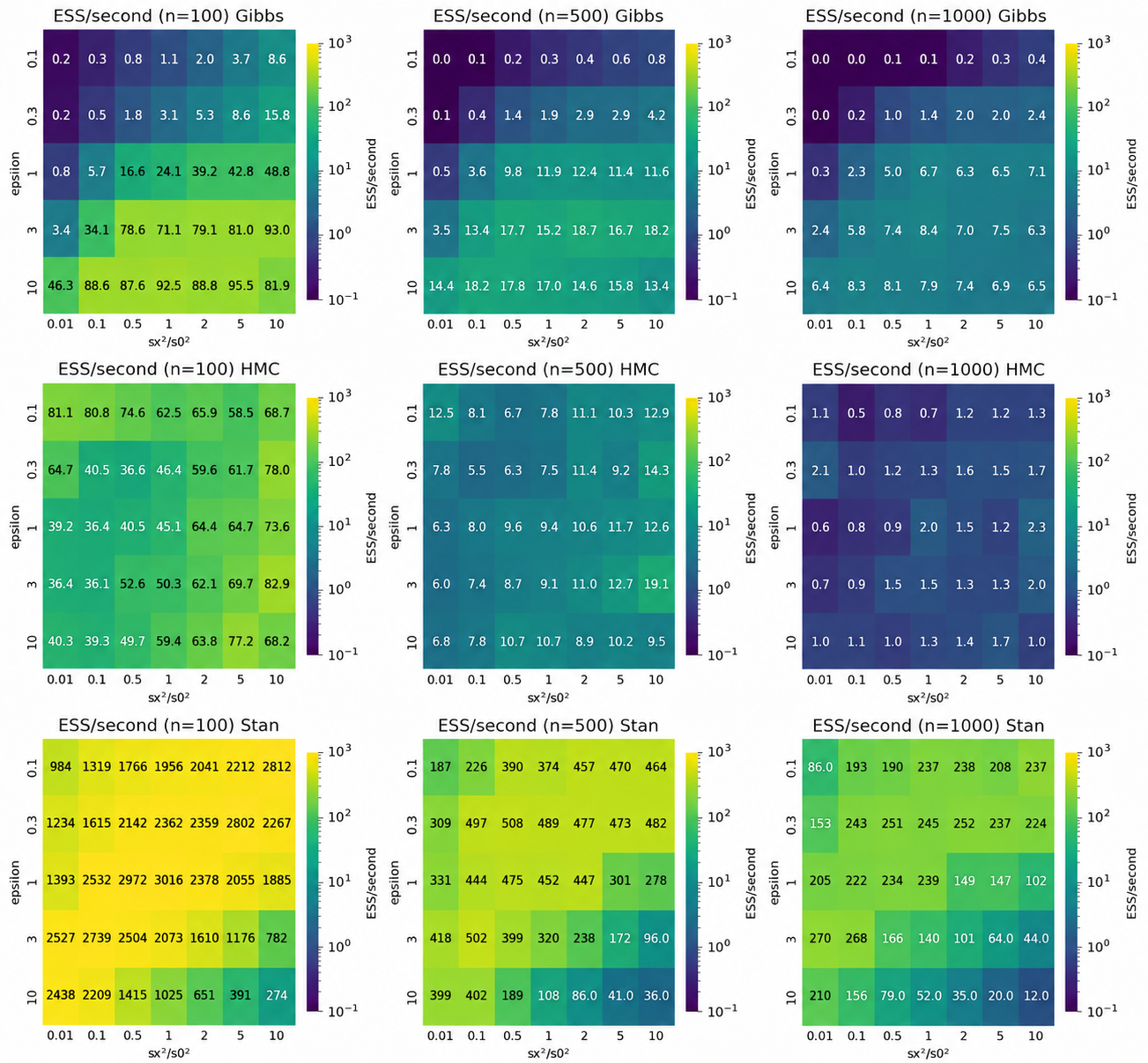}
\caption{ESS/second for Gibbs sampler compared to HMC under the Gaussian mean model, with varying $\epsilon$, $s_x^2/s_0^2$, and $n$. The second row contains results from a hand-tuned implementation of HMC, while the bottom row shows the additional performance boost from using \Stan.}
\label{fig:gaussian_ess_sec_known}
\end{figure}

For this model, the log-joint density for the parameters $(\theta, \mathbf{x})$ given the observation $s_{dp}$ is: 
\begin{equation}
    \log p(\theta, \mathbf{x} | s_{dp}) = -\frac{\theta^2}{2\sigma_0^2} - \sum_{i=1}^n \frac{(x_i - \theta)^2}{2\sigma_x^2} - \frac{(s_{dp} - \frac{1}{n}\sum \text{clamp}(x_i))^2}{2\sigma_{dp}^2} + \text{Const}.
\end{equation}
The gradient with respect to $x_i$ depends on an indicator function $\mathbb{I}_i = \mathbb{I}(|x_i| < C)$:
\begin{align}
    \frac{\partial \log p}{\partial \theta} &= -\frac{\theta}{\sigma_0^2} + \frac{n(\bar{x} - \theta)}{\sigma_x^2} \\
    \frac{\partial \log p}{\partial x_i} &= -\frac{x_i - \theta}{\sigma_x^2} + \frac{s_{dp} - \frac{1}{n}\sum [x_j]_C}{n\sigma_{dp}^2} \cdot \mathbb{I}_i.
\end{align}

The hessian is calculated similarly. In both the gradient and hessian, the terms with respect to $x_i$ have a component due to the data likelihood and a component due to the likelihood of the observed private statistic $s_{dp}$. Thus, when evaluated outside the clamped region $C$, only the component due to the data likelihood will be active.

We can see in Figure~\ref{fig:gaussian_ess_sec_known} that the Gibbs sampler struggles to mix in the high privacy noise-high coupling regime where $\epsilon$ and $s_x^2/s_0^2$ decreases, while HMC signficantly outperforms Gibbs in this regime and maintains robust performance across all different settings. We also note that while for Gibbs the top left region corresponding to small $\epsilon$ and $s_x^2/s_0^2$ is difficult, it is easiest for HMC. We also see in the same figure that implementation via \Stan far outperforms both Gibbs and our implementation of HMC in all regimes. 


\subsection{Linear regression noncentered parameterization}
\label{ap:linreg_noncenter}
We consider the hierarchical linear regression model
\[
x_i\mid\mu,\Phi\sim\mathcal{N}_p(\mu,\Phi^{-1}),
\qquad
y_i\mid x_i,\beta,\tau
\sim\mathcal{N}\!\left((1,x_i^\top)\beta,\tau^{-1}\right),
\]
where $\beta\in\mathbb{R}^{p+1}$ contains the intercept and
regression coefficients, $\tau$ is the response precision,
and $\mu$ and $\Phi$ are the covariate mean and precision matrix.
We specify the priors
\[
\begin{aligned}
\beta\mid\tau
&\sim\mathcal{N}_{p+1}\!\left(m_\beta,(\tau V)^{-1}\right),
&
\tau&\sim\operatorname{Gamma}(a_\tau/2,b_\tau/2),\\
\mu&\sim\mathcal{N}_p(\theta_\mu,\Sigma_\mu),
&
\Phi&\sim\operatorname{Wishart}_p(\nu_\Phi,W_\Phi).
\end{aligned}
\]
Here $m_\beta$ is the prior mean of $\beta$, $V$ is a fixed
positive-definite precision factor, and $\theta_\mu$ and
$\Sigma_\mu$ are the prior mean and covariance of $\mu$.
The Gamma distribution uses shape and rate parameters, while
$\nu_\Phi$ and $W_\Phi$ denote the Wishart degrees of freedom
and scale matrix. 

Let $L_V$, $L_{\Sigma_\mu}$, and $L_\Phi$ be the lower-triangular
Cholesky factors satisfying
\[
V=L_VL_V^\top,\qquad
\Sigma_\mu=L_{\Sigma_\mu}L_{\Sigma_\mu}^\top,\qquad
\Phi=L_\Phi L_\Phi^\top.
\]
We use the non-centered parameterization
\[
\begin{aligned}
\beta &= m_\beta + \tau^{-1/2}L_V^{-\top} z_\beta,
& z_\beta &\sim \mathcal{N}_{p+1}(0,I_{p+1}),\\
\mu &= \theta_\mu + L_{\Sigma_\mu} z_\mu,
& z_\mu &\sim \mathcal{N}_p(0,I_p),\\
x_i &= \mu + L_\Phi^{-\top} z_{x_i},
& z_{x_i} &\sim \mathcal{N}_p(0,I_p),\\
y_i &= (1,x_i^\top)\beta + \tau^{-1/2}z_{y_i},
& z_{y_i} &\sim \mathcal{N}(0,1).
\end{aligned}
\]

Writing
\[
z=(z_\beta,z_\mu,z_{x_1},\ldots,z_{x_n},
z_{y_1},\ldots,z_{y_n}),
\]
the posterior in these coordinates is
\[
\begin{aligned}
p(z,\tau,\Phi\mid s_{\mathrm{dp}})
\propto\;&
p\!\left(s_{\mathrm{dp}}\mid
x(z,\tau,\Phi),y(z,\tau,\Phi)\right)
p(\tau)p(\Phi)p(z_\beta)p(z_\mu)\\
&\times\prod_{i=1}^n p(z_{x_i})p(z_{y_i}),
\end{aligned}
\]
where the latent data are reconstructed through the transformations
above. 

\subsection{Logistic regression via objective perturbation }
\label{app:objective_perturbation_posterior}We derive the likelihood of the objective-perturbed release
$\tilde{\beta}$ conditional on the confidential data $(X,y)$ for logistic regression.
Let $x_i\in\mathbb{R}^d$ denote the covariate vector, including
the intercept, and let $X$ have rows $x_i^\top$. The logistic
negative log-likelihood contribution from a single confidential data point is $\ell_i(b;x_i,y_i)
=
\log\!\left(1+e^{x_i^\top b}\right)-y_i x_i^\top b.$
The mechanism releases $\tilde{\beta}
=
\arg\min_{b\in\mathbb{R}^d}
\left\{
\sum_{i=1}^n \ell_i(b;x_i,y_i)
+\frac{\gamma}{2}\|b\|_2^2
+V^\top b
\right\},$
where $\gamma>0$ and $V$ has known density $p_V$.
Dividing the entire objective by $n$ gives the same minimizer.

The first-order optimality condition expresses the perturbation
as a function of the released coefficients: 
\[
V(\tilde{\beta};X,y)
=
-\sum_{i=1}^n\nabla\ell_i(\tilde{\beta};x_i,y_i)
-\gamma\tilde{\beta} =
\sum_{i=1}^n
\left\{y_i-\sigma(x_i^\top\tilde{\beta})\right\}x_i
-\gamma\tilde{\beta}
\] 
where $\sigma(t)=(1+e^{-t})^{-1}$.
Its Jacobian with respect to $\tilde{\beta}$ is $\frac{\partial V}{\partial\tilde{\beta}^\top}
=
-\left(X^\top WX+\gamma I_d\right),
W=\operatorname{diag}(w_1,\ldots,w_n),$
with $w_i
=
\sigma(x_i^\top\tilde{\beta})
\left\{1-\sigma(x_i^\top\tilde{\beta})\right\}.$
Since $\gamma>0$, the penalized objective is strongly convex
and the map between $V$ and $\tilde{\beta}$ is one-to-one.
Moreover, $X^\top WX+\gamma I_d$ is positive definite, so $\left|
\det\!\left(
\frac{\partial V}{\partial\tilde{\beta}^\top}
\right)
\right|
=
\det\!\left(X^\top WX+\gamma I_d\right).$
The change-of-variables formula therefore gives the release
likelihood
\[
p(\tilde{\beta}\mid X,y)
=
p_V\!\left(V(\tilde{\beta};X,y)\right)
\det\!\left(X^\top WX+\gamma I_d\right).
\]

In particular, for $V\sim N_d(0,\sigma_V^2I_d)$,
\[
p(\tilde{\beta}\mid X,y)
=
(2\pi\sigma_V^2)^{-d/2}
\exp\!\left\{
-\frac{\|V(\tilde{\beta};X,y)\|_2^2}{2\sigma_V^2}
\right\}
\det\!\left(X^\top WX+\gamma I_d\right).
\]
Thus, up to constants independent of the augmented state, the
log-likelihood contribution used in HMC is
\[
\log p(\tilde{\beta}\mid X,y)
=
-\frac{\|V(\tilde{\beta};X,y)\|_2^2}{2\sigma_V^2}
+\log\det\!\left(X^\top WX+\gamma I_d\right)
+\mathrm{const}.
\]

Writing $\eta$ for the parameters of the covariate model,
the augmented posterior is
\[
p(\beta,\eta,X,y\mid\tilde{\beta})
\propto
p(\tilde{\beta}\mid X,y)\,
p(y\mid X,\beta)\,
p(X\mid\eta)\,
p(\beta,\eta).
\]
Here $\tilde{\beta}$ is the observed release, whereas $\beta$
is the unknown population regression coefficient.
When private covariate moments are also released, their
conditional likelihood multiplies this expression, provided
the two mechanisms use independent randomness conditional
on the confidential data.

\paragraph{Non-centered parameterization.}
We use a non-centered parameterization to reduce dependence between
the model parameters and latent data. For the regression coefficients
and covariate concentration parameter, we write
\[
\beta=\sqrt{s_0^2}\,z_\beta,
\qquad z_\beta\sim\mathcal{N}_2(0,I_2),
\]
\[
\log\kappa_x=\mu_\kappa+\sigma_\kappa z_\kappa,
\qquad z_\kappa\sim\mathcal{N}(0,1),
\]
where $\mu_\kappa=\log 10$ and $\sigma_\kappa=1$.
These transformations express the corresponding priors in terms of
standard normal variables.

For the latent covariates, define
$\alpha_x=m_x\kappa_x$ and $\beta_x=(1-m_x)\kappa_x$.
An initial approach used the inverse-CDF transformation
\[
u_i=F_{\mathrm{Beta}}^{-1}
\bigl(\Phi(z_{x,i});\alpha_x,\beta_x\bigr),
\qquad z_{x,i}\sim\mathcal{N}(0,1),
\]
where $\Phi$ denotes the standard normal CDF.
In exact arithmetic, this construction produces the desired Beta
distribution from parameter-independent innovations. In our
implementation, however, numerical instability in evaluating and
differentiating this transformation made it unsuitable for HMC,
particularly for extreme probabilities and Beta shape parameters.

We instead standardize the covariates on the logit scale.
For $T_i=\operatorname{logit}(u_i)$, the conditional mean and variance are
\[
\mu_T=\psi(\alpha_x)-\psi(\beta_x),
\qquad
\sigma_T^2=\psi_1(\alpha_x)+\psi_1(\beta_x),
\]
where $\psi$ and $\psi_1$ are the digamma and trigamma functions.
We then write
\[
T_i=\mu_T+\sigma_T z_{x,i},
\qquad
u_i=\operatorname{logit}^{-1}(T_i),
\qquad
x_i=2u_i-1.
\]
This transformation removes the conditional location and scale
variation in $T_i$, while preserving the Beta covariate model exactly.
In particular, we do not assign a standard normal distribution to
$z_{x,i}$. Its density is obtained by change of variables:
\[
p(z_{x,i}\mid m_x,\kappa_x)
=
p_{\mathrm{Beta}}(u_i\mid\alpha_x,\beta_x)
\,\sigma_T u_i(1-u_i).
\]
Equivalently,
\[
\log p(z_{x,i}\mid m_x,\kappa_x)
=
\log\sigma_T-\log B(\alpha_x,\beta_x)
+\alpha_x\log u_i+\beta_x\log(1-u_i),
\]
where $B$ is the beta function. For numerical stability, the logarithms
are evaluated directly from $T_i$ using stable log-sigmoid expressions.
Although $z_{x,i}$ has conditional mean zero and variance one,
its distribution retains shape dependence on $(m_x,\kappa_x)$;
this transformation therefore provides partial rather than complete
non-centering of the covariate hierarchy.

Finally, for the Gaussian relaxation of the binary responses, we define
\[
\mu_i=\operatorname{logit}^{-1}(\beta_0+\beta_1x_i),
\qquad
\sigma_{y_i}^2=\mu_i(1-\mu_i)+10^{-6},
\]
and write
\[
y_i^{\mathrm{cont}}=\mu_i+\sigma_{y_i}z_{y,i},
\qquad z_{y,i}\sim\mathcal{N}(0,1).
\]
The small variance offset provides numerical stabilization.
The reconstructed covariates and continuous responses enter the
private-release likelihoods. These reparameterizations preserve the
continuous surrogate posterior; the Gaussian replacement of the
Bernoulli responses remains a separate modeling approximation.

\subsection{Privacy calibration for logistic regression}
\label{app:logreg_privacy_calibration}

Our logistic-regression experiment releases an objective-perturbed
coefficient estimate and privatized first and second covariate
moments. We allocate
\[
\epsilon_{\mathrm{op}}=0.9\epsilon,
\qquad
\epsilon_{\mathrm{mom}}=0.1\epsilon,
\qquad
\delta=n^{-2}.
\]
We calibrate both releases under replacement adjacency, so their
joint release satisfies $(\epsilon,\delta)$-DP.

\paragraph{Adjacency conventions.}
Under replacement adjacency, neighboring datasets have the same
size and differ in one record. Under add/remove adjacency,
neighboring datasets differ by the addition or removal of one
record, so their sizes differ by one.
The objective-perturbation guarantee of
\citet{kifer2012private} uses add/remove adjacency
(Definition~1). We therefore adjust its privacy parameters
before applying it in our replacement-adjacency setting.

A replacement can be expressed as two add/remove changes:
remove the original record, then add its replacement.
Specifically, for replacement neighbors $D$ and $D'$, let $D_-$
be the dataset obtained by removing their differing record.
If a release satisfies
$(\epsilon',\delta')$-DP under
add/remove adjacency, then, for every measurable output set $O$,
\[
\begin{aligned}
P(\widetilde{\beta}\in O\mid D)
&\leq e^{\epsilon'}
      P(\widetilde{\beta}\in O\mid D_-)
      +\delta'\\
&\leq e^{2\epsilon'}
      P(\widetilde{\beta}\in O\mid D')
      +(1+e^{\epsilon'})\delta'.
\end{aligned}
\]
Thus, we choose
\[
\epsilon'=\frac{\epsilon_{\mathrm{op}}}{2},
\qquad
\delta'
=\frac{\delta}{1+e^{\epsilon'}},
\]
which yields an $(\epsilon_{\mathrm{op}},\delta)$ guarantee
under replacement adjacency. These calibration parameters are
held fixed throughout the neighboring-dataset comparison,
including at the intermediate dataset $D_-$.

\paragraph{Objective-perturbation calibration.}
For $z_i=(1,x_i)^\top$, with $x_i\in[-1,1]$ and
$y_i\in\{0,1\}$, define the logistic loss
\[
\ell_i(\beta)
=\log\!\left(1+e^{z_i^\top\beta}\right)
-y_i z_i^\top\beta.
\]
Writing $p_i(\beta)=\operatorname{logit}^{-1}(z_i^\top\beta)$,
its gradient and Hessian are
\[
\nabla\ell_i(\beta)=(p_i(\beta)-y_i)z_i,
\qquad
\nabla^2\ell_i(\beta)
=p_i(\beta)(1-p_i(\beta))z_i z_i^\top.
\]
Since $\|z_i\|_2\leq R=\sqrt{2}$, these satisfy
\[
\|\nabla\ell_i(\beta)\|_2\leq R,
\qquad
\lambda_{\max}\!\left(\nabla^2\ell_i(\beta)\right)
\leq \frac{R^2}{4}.
\]
The loss is convex with a continuous Hessian of rank at most
one, satisfying the loss assumptions of Theorem~2 in
\citet{kifer2012private}.

Applying their Gaussian objective-perturbation calibration with
the internal add/remove budgets gives
\[
\gamma=\frac{R^2}{2\epsilon'}
       =\frac{2}{\epsilon_{\mathrm{op}}},
\qquad
\sigma_V
=\frac{R}{\epsilon'}
 \sqrt{8\log\!\left(\frac{2}{\delta'}\right)
       +4\epsilon'}.
\]
We draw $V\sim\mathcal{N}_2(0,\sigma_V^2I_2)$ and release
\[
\widetilde{\beta}
=
\arg\min_{\beta\in\mathbb{R}^2}
\left\{
\sum_{i=1}^{n}\ell_i(\beta)
+\frac{\gamma}{2}\|\beta\|_2^2
+V^\top\beta
\right\}.
\]
The positive quadratic penalty ensures a unique minimizer.
This expression uses the summed loss: dividing the entire
objective by $n$ leaves the minimizer unchanged, but requires
dividing both the penalty and perturbation terms by $n$ as well.

\paragraph{Covariate moments and the combined guarantee.}
For $u_i=(x_i+1)/2\in[0,1]$, we additionally release
\[
q(u)=
\left(
\frac{1}{n}\sum_{i=1}^{n}u_i,\,
\frac{1}{n}\sum_{i=1}^{n}u_i^2
\right)^\top
\]
using the $K$-norm mechanism
\citep{hardt2010geometry,awan2021structure}.
Let
\[
K=\operatorname{conv}
\left\{
(u-v,u^2-v^2)^\top:\ u,v\in[0,1]
\right\}
\]
be the sensitivity body for one record, and let $\|\cdot\|_K$
denote its Minkowski functional. Under replacement adjacency,
$q(u)-q(u')\in K/n$. Consequently, the release
\[
\widetilde q=q(u)+\frac{N_K}{n\epsilon_{\mathrm{mom}}},
\qquad
p(N_K)\propto\exp(-\|N_K\|_K),
\]
satisfies $(\epsilon_{\mathrm{mom}},0)$-DP.

Using independent randomness for the two releases, basic
composition gives
\[
(\widetilde{\beta},\widetilde q)
\quad\text{is}\quad
(\epsilon_{\mathrm{op}}+\epsilon_{\mathrm{mom}},\delta)
=(\epsilon,\delta)\text{-DP}.
\]

\subsection{Gaussian location-scale Gibbs geometry, centered versus non-centered}
\label{app:gaussian_gibbs_geometry}

\begin{figure}[htbp]
\centering
\includegraphics[
    width=0.7\linewidth,
    height=0.45\textheight,
    keepaspectratio
]{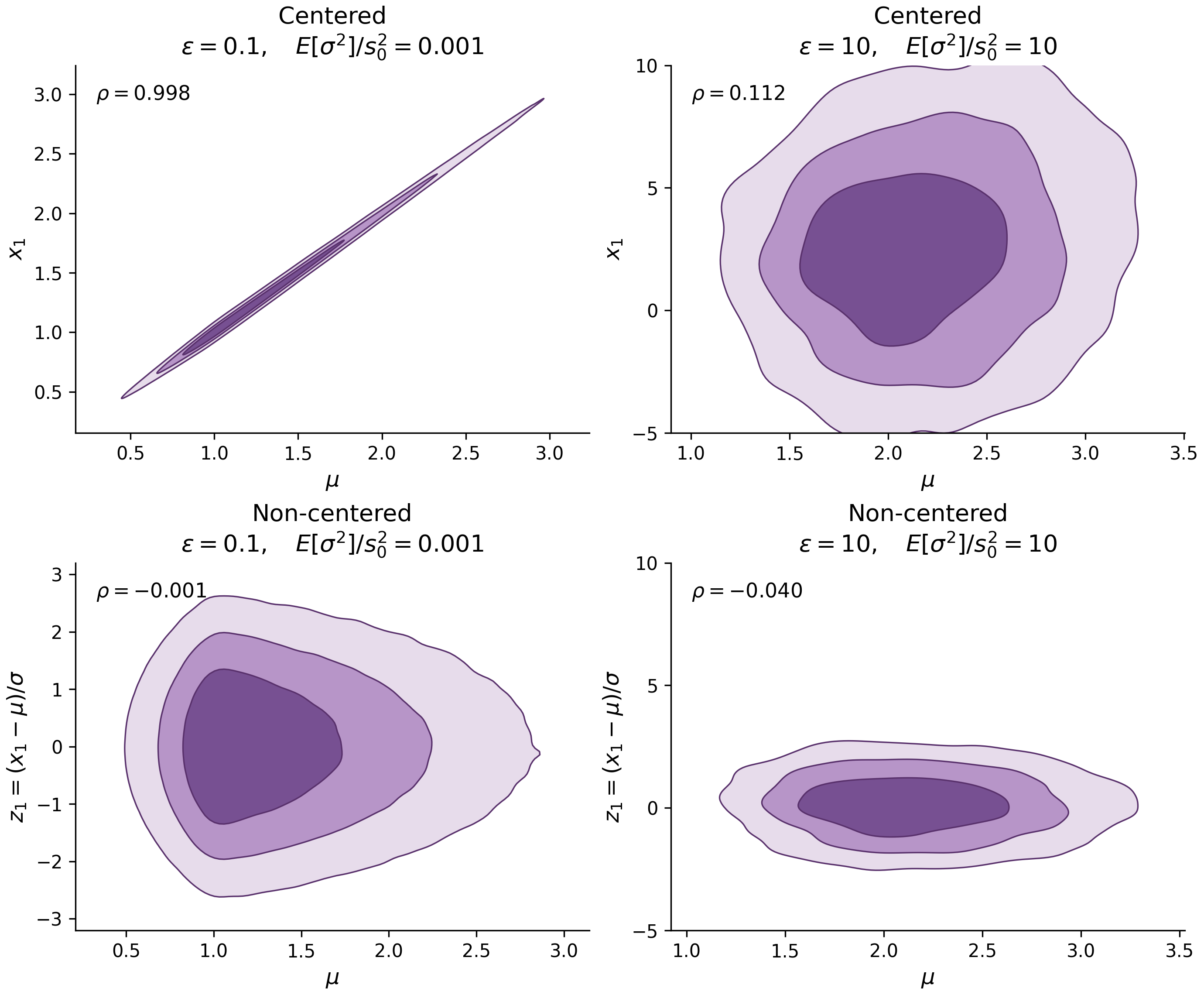}
\caption{Marginal posterior geometry in the Gaussian location-scale
model ($n=100$). Each column shows the same posterior in centered
$(\mu,x_1)$ and non-centered $(\mu,z_1)$ coordinates, where
$z_1=(x_1-\mu)/\sigma$. Non-centering reduces the strong dependence
under high privacy noise and strong prior coupling.}
\label{fig:gaussian_gibbs_geometry}
\end{figure}

Figure~\ref{fig:gaussian_gibbs_geometry} illustrates how non-centering
reduces parameter--data dependence under strong privacy and strong
prior coupling. In the low-noise, weak-coupling regime, both
representations exhibit weak dependence in the displayed marginals.
The advantage of centered Gibbs in this regime also reflects its
conjugate parameter updates, which these marginal plots do not capture.

\subsection{Additional simulation results}
\label{app:additional_sim}
\begin{figure}[t]
\centering
\includegraphics[width=1\textwidth]{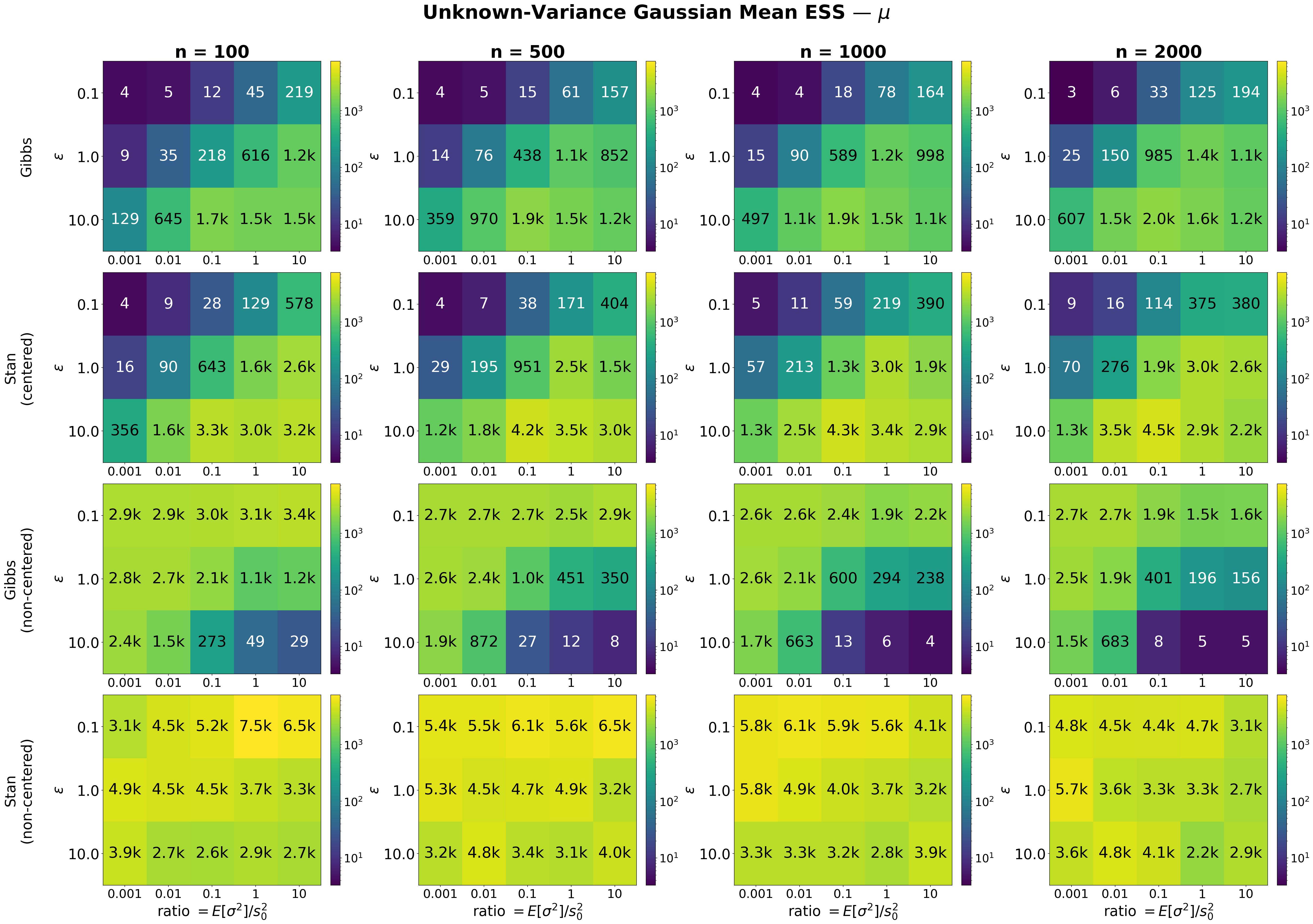}
\caption{ESS for Gibbs sampler compared to \Stan under both centered and non-centered parameterizations for the Gaussian model with unknown variance, with varying $\epsilon$, $\frac{\mathbb{E}[\sigma^2]}{s_0^2}$, and $n$.}
\label{fig:gaussian_ess}
\end{figure}

\begin{figure*}[t]
\centering
\includegraphics[width=1\textwidth]{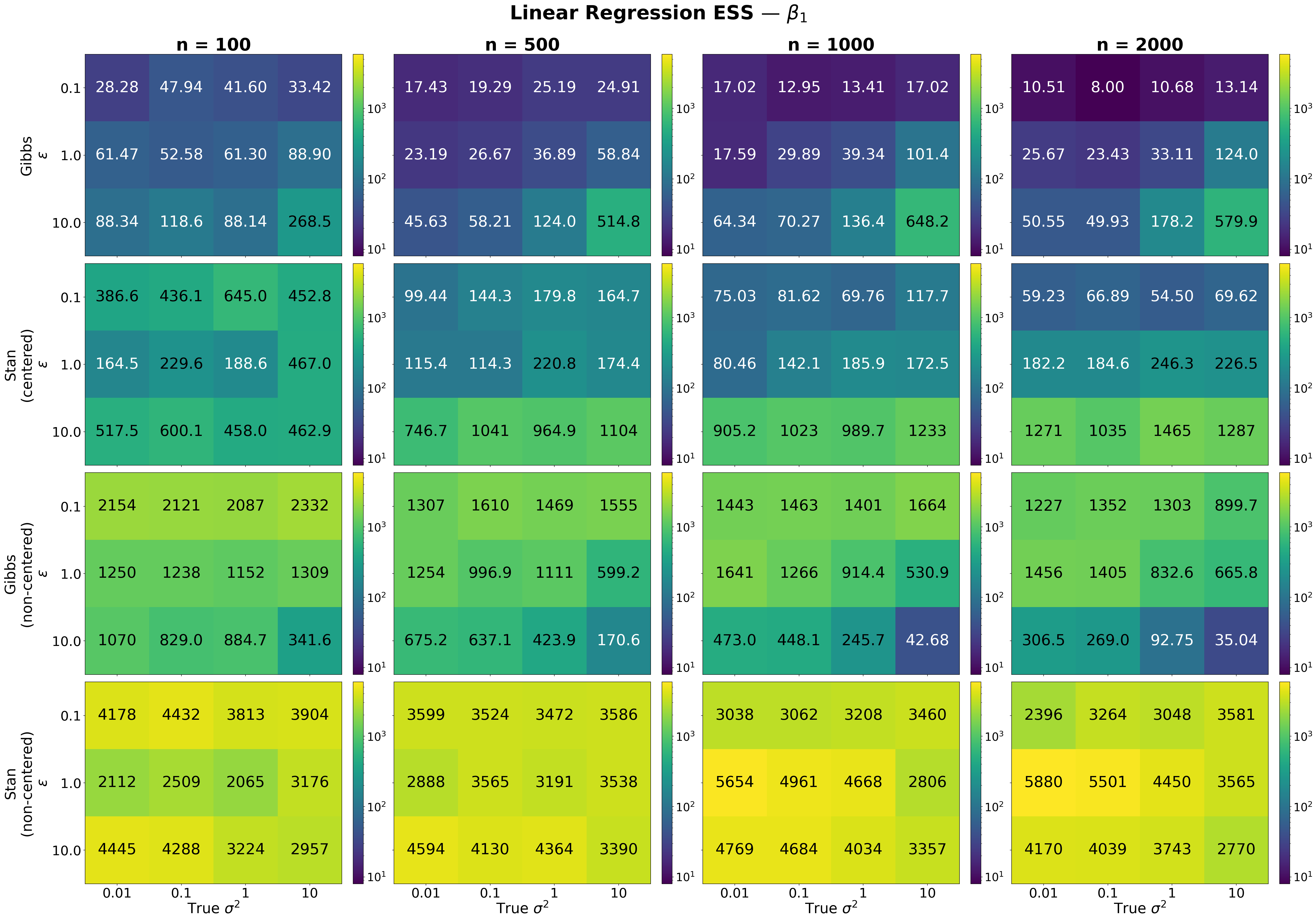}
\caption{ESS for Gibbs sampler compared to \Stan under the Linear regression model, with varying $\epsilon$, $s_0^2$, and $n$.}
\label{fig:linreg_stan_gibbs_ess}
\end{figure*}

\begin{figure*}[t]
\centering
\includegraphics[width=1\textwidth]{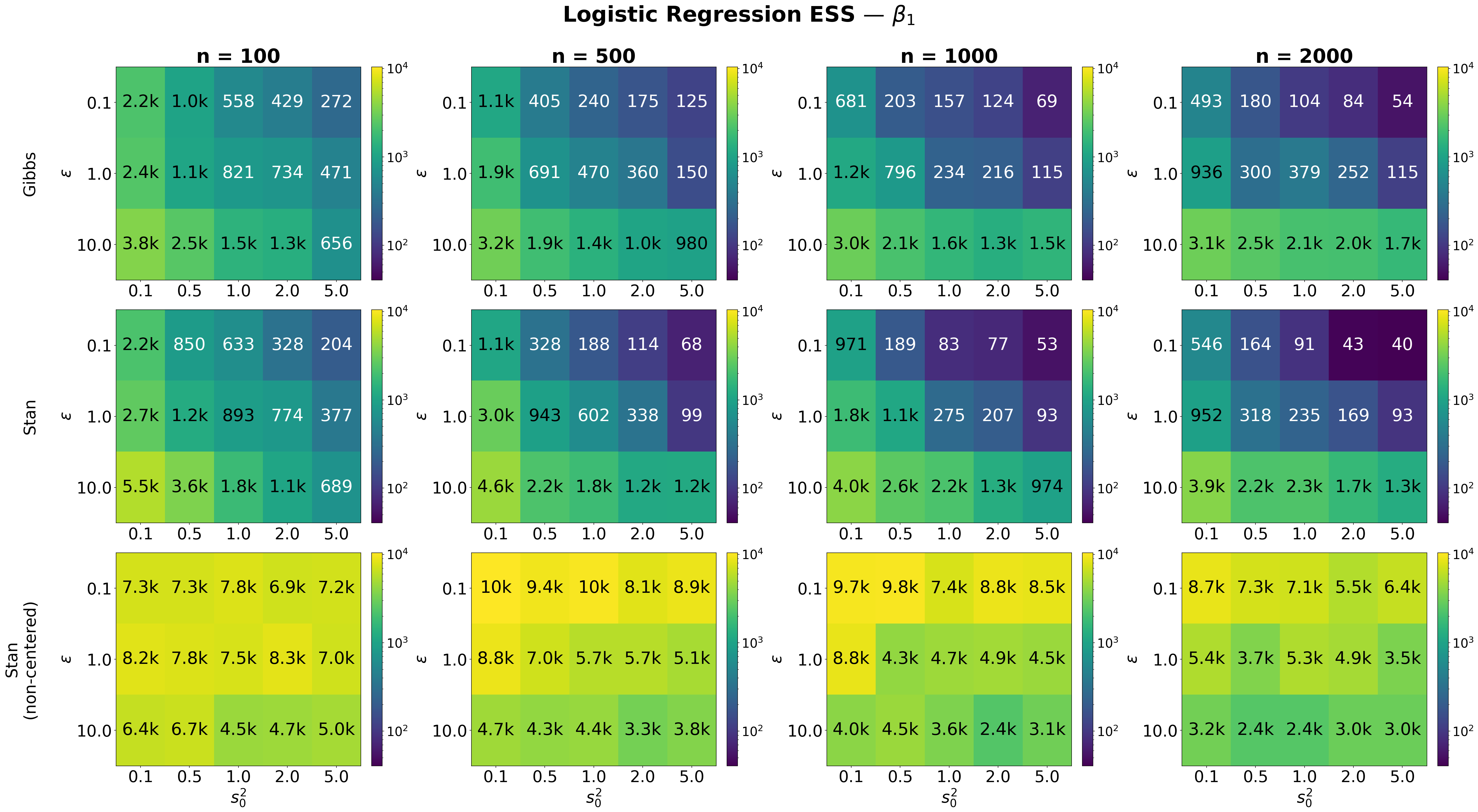}
\caption{ESS for $\beta_1$ using \Stan compared to Gibbs sampler for objective perturbation for logistic regression model, with varying $\epsilon$, $s_0^2$, and $n$.}
\label{fig:logreg_ess}
\end{figure*}

In this section, we show results for raw ESS for all our simulation experiments from section~\ref{sec:simulations}. In Figure~\ref{fig:gaussian_ess}, we show the results for ESS for the Gaussian location-scale model simulation from section~\ref{subsec:gaussian_simulation}. In Figure~\ref{fig:linreg_stan_gibbs_ess}, we show the results for ESS for the hierarchical linear regression model simulation from section~\ref{subsec:linreg}. Finally in Figure~\ref{fig:logreg_ess} we show the results for ESS for the logistic regression model simulation from section~\ref{subsec:logreg}.

\subsection{Continuous relaxation approximation for logistic regression}
\label{sec:continuous_relaxation}

\begin{figure*}[t]
\centering
\includegraphics[width=1\textwidth]{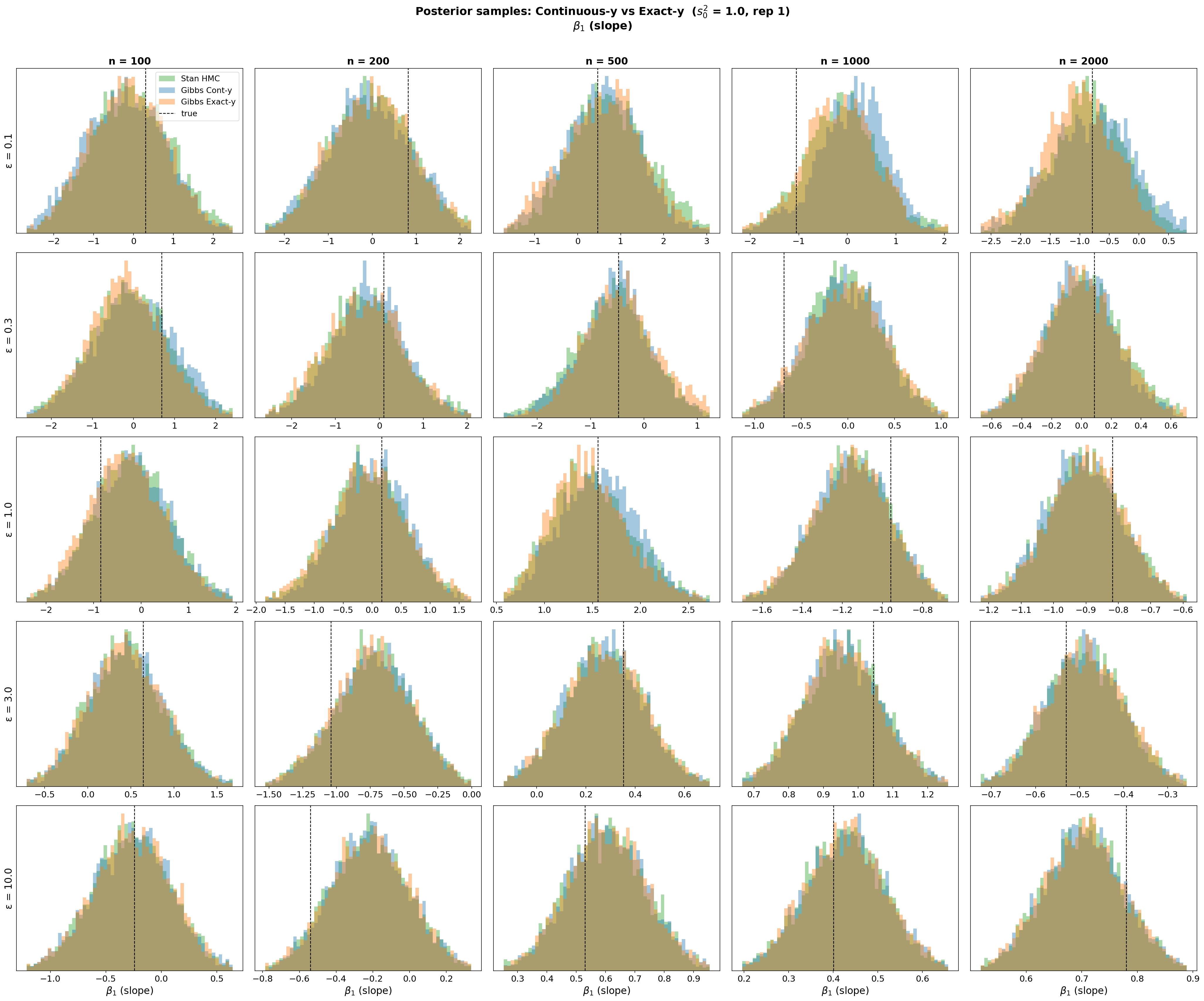}
\caption{Posterior samples for logistic regression from the Gibbs sampler using both the exact posterior as well as a continuous relaxation approximation, and the samples from \Stan using continuous relaxation.}
\label{fig:logistic_relaxation}
\end{figure*}

In this section, we study the effects of using our continuous relaxation as an approximation to the posterior we target in our logistic regression experiment which involves discrete variables. In particular, we compare our relaxation 
$y_i\mid x_i,\beta
\sim N\!\left(
\pi_i,\;\pi_i(1-\pi_i)+10^{-6}
\right),
\pi_i=\operatorname{logit}^{-1}(z_i^\top\beta)$ to the original likelihood with $P(y_i = 1\mid x_i, \beta) = \pi_i.$ In Figure~\ref{fig:logistic_relaxation}, we plot the posterior samples obtained from running a Gibbs sampler on both the original likelihood and our relaxation, in addition to \Stan using our relaxation. We observed that there is no significant difference in the samples produced. 

\begin{figure*}[t]
\centering
\includegraphics[width=1\textwidth]{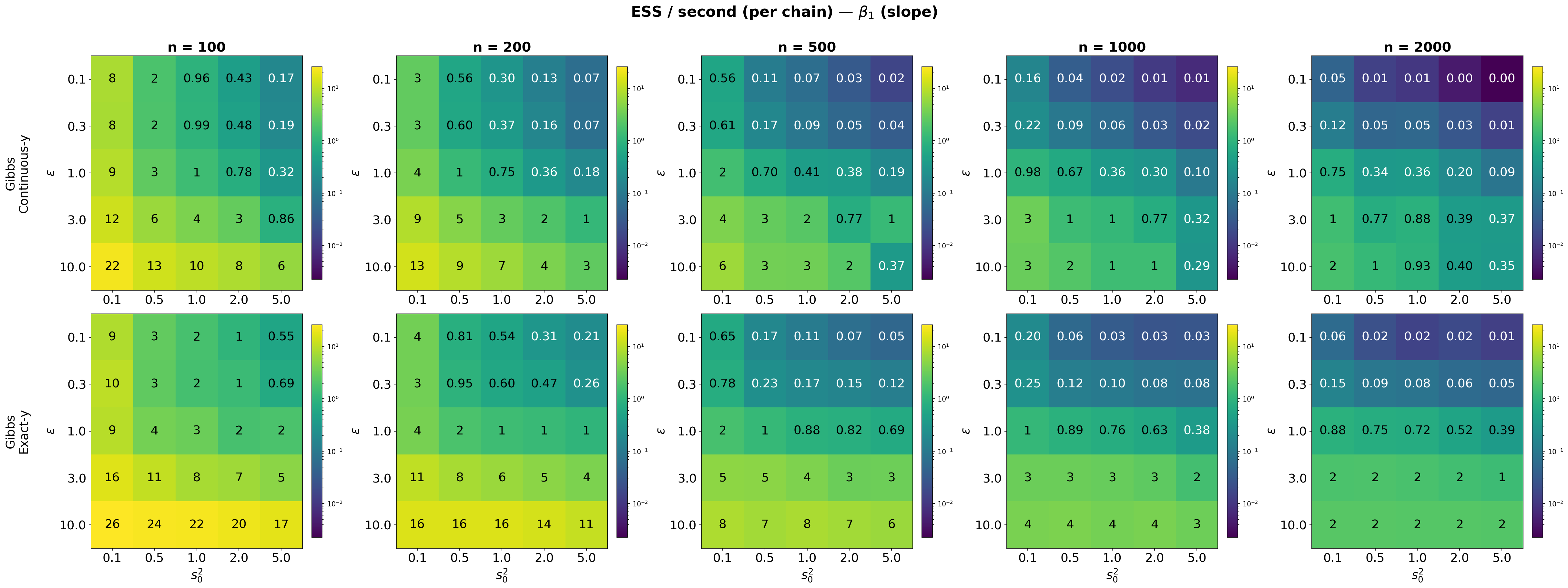}
\caption{ESS/second for Gibbs sampler using both the exact posterior as well as a continuous relaxation approximation for logistic regression model, with varying $\epsilon$, $s_0^2$, and $n$.}
\label{fig:logistic_relaxation_ess}
\end{figure*}

In Figure\ref{fig:logistic_relaxation_ess}, we study how the mixing efficiency differs from running a Gibbs sampler on both the original likelihood and our relaxation using the same experimental settings as in~\ref{subsec:logreg}, and further observe no significant difference. 

\end{document}